\documentclass[aps,prb,reprint,superscriptaddress,longbibliography,floatfix]{revtex4-2}

\usepackage[utf8]{inputenc}
\usepackage[T1]{fontenc}
\usepackage{lmodern}
\usepackage{graphicx}
\usepackage{dcolumn}
\usepackage{bm}
\usepackage{amsmath,amssymb}
\usepackage[colorlinks=true,linkcolor=blue,citecolor=blue,urlcolor=blue]{hyperref}
\usepackage[caption=false]{subfig}
\usepackage{multirow}
\usepackage[table]{xcolor}
\usepackage{colortbl}
\newcolumntype{d}[1]{D{.}{.}{#1}}
\graphicspath{{figures/}}

\newcommand{\muB}{\mu_{B}}

\begin{document}

\title{Magnetic reconstruction at ABC–ABA stacking solitons in trilayer graphene}

\author{Andr\'as Balogh}
\thanks{These authors contributed equally to this work.}
\affiliation{ELTE E\"otv\"os Lor\'and University, Department of Biological Physics, 1117 Budapest, Hungary}

\author{M\'arton Szendr\H{o}}
\thanks{These authors contributed equally to this work.}
\affiliation{Institute of Technical Physics and Materials Science, HUN-REN Centre for Energy Research, 1121 Budapest, Hungary}

\author{Imre Hagym\'asi}
\affiliation{Institute for Solid State Physics and Optics, HUN-REN Wigner Research Centre for Physics, 1121 Budapest, Hungary}

\author{J\'anos Koltai}
\affiliation{ELTE E\"otv\"os Lor\'and University, Department of Biological Physics, 1117 Budapest, Hungary}

\author{P\'eter Nemes-Incze}
\affiliation{Institute of Technical Physics and Materials Science, HUN-REN Centre for Energy Research, 1121 Budapest, Hungary}
\affiliation{MTA-HUN-REN EK Lendület “Momentum” Topology in Nanomaterials Research Group, 1121 Budapest, Hungary}

\author{Zolt\'an Tajkov}
\affiliation{ELTE E\"otv\"os Lor\'and University, Department of Physics of Complex Systems, 1117 Budapest, Hungary}
\affiliation{Institute of Technical Physics and Materials Science, HUN-REN Centre for Energy Research, 1121 Budapest, Hungary}

\author{P\'eter Vancs\'o}
\email{vancso.peter@ek.hun-ren.hu}
\affiliation{Institute of Technical Physics and Materials Science, HUN-REN Centre for Energy Research, 1121 Budapest, Hungary}

\makeatletter
\def\@thanks{%
  \footnotetext[1]{These authors contributed equally to this work.}%
}
\makeatother

\date{\today}

\begin{abstract}
In layered magnetic materials, displacing one atomic layer relative to another changes the alignment of magnetic moments between neighboring layers. Whether the system tolerates this geometrically induced alignment or responds through a local reversal of magnetic order is a central question in structurally inhomogeneous layered materials. We address this question
for itinerant magnetism in trilayer graphene at stacking solitons between rhombohedral (ABC) and Bernal (ABA) domains, combining atomistic relaxation with a mean-field tight-binding Hubbard model. We identify four stacking pathways with distinct consequences for interlayer spin alignment. While two preserve the antiferromagnetic arrangement, the other two involve a local ABB registry that geometrically transforms the interlayer spin alignment from antiferromagnetic to ferromagnetic. Spin reversal could relieve this unfavorable alignment, but we observe it along only one pathway, at a strongly strained, nearly flat boundary with moments localized in the ABB region. Under these conditions, enhanced moments and small interlayer separation strengthen the magnetic interaction, favoring magnetic domain wall formation in the middle layer. Beyond enhancing local moments, strain also stabilizes magnetism over a wider range of stacking configurations. This allows spin polarization to extend into regions with stackings that are nonmagnetic in the homogeneous limit or where adjacent layers are partially decoupled. Magnetic moments can thus remain substantial even where magnetism would otherwise not be expected. Our results establish structural relaxation as a key determinant of magnetic reconstruction at stacking solitons, with strain and corrugation controlling whether the response is limited to moment modulation or extends to spin reversal.
\end{abstract}

\maketitle

\section{Introduction}\label{sec:intro}

The relative stacking of atomically thin layers provides a versatile degree of freedom for controlling the electronic and magnetic properties of van der Waals materials. Small lateral displacements between adjacent layers can substantially modify orbital hybridization, electronic correlations, and interlayer magnetic interactions without changing the chemical composition of the material. A striking example is bilayer CrI$_3$, in which the interlayer exchange favors either ferromagnetic (FM) or antiferromagnetic (AFM) alignment depending on the stacking registry~\cite{Sivadas2018}. When this registry varies in space, the magnetic order can follow, and ferromagnetic and antiferromagnetic regions coexist in moir\'e magnetic textures~\cite{XuY2022,Song2021}. Whether such a texture forms is determined by an energy balance: the energy gained by locally following the stacking-preferred alignment must outweigh the cost of the magnetic domain walls separating the regions~\cite{XuY2022,Hejazi2020}.

This coupling between structural and magnetic textures offers opportunities for controlling magnetic order through lattice degrees of freedom. Such control is attractive for spintronic applications, where magnetic domain walls may serve as functional elements in memory and logic devices, while antiferromagnetic textures offer the advantages of reduced stray fields and fast spin dynamics~\cite{Parkin2008,Allwood2005,Jungwirth2016,Godinho2024}. In layered crystals, the natural structural counterpart of a magnetic domain wall is a stacking soliton: a nanoscale region in which the relative translation of adjacent layers varies continuously, joining two stacking domains without breaking bonds~\cite{Alden2013}. It is therefore natural to ask whether structural solitons are accompanied by magnetic domain walls and what determines the coupling between the two.

Trilayer graphene offers an ideal platform for addressing this question, as both its low-energy electronic structure and interaction-induced magnetism are highly sensitive to stacking. Bernal (ABA) and rhombohedral (ABC) trilayer graphene exhibit markedly different electronic dispersions: ABA stacking retains semimetallic bands with coexisting linear and parabolic contributions, whereas ABC stacking features flatter low-energy bands and enhanced electronic correlation effects~\cite{Koshino2009,Zhang2010}. At charge neutrality, theory predicts a layer-antiferromagnetic ground state in ABC multilayers~\cite{XuDH2012,Pamuk2017}, in which the spins in each layer alternate up and down between the two sublattices, and atoms stacked directly above each other in neighboring layers carry opposite spins with moments of order $10^{-3}\,\muB$ per atom. Experiments support this picture: ABC trilayers show a symmetry-broken insulating state consistent with layer-antiferromagnetic order~\cite{Lee2014}. Going beyond the mean-field description, combined STM and DMRG studies of thicker rhombohedral multilayers have revealed competing correlated ground states in the surface flat band~\cite{hagymasi2022observation}; whether a similar competition arises in trilayers, where all three layers remain strongly hybridized, remains open. Despite their different electronic structures, hybrid-functional calculations also predict similar patterns of antiferromagnetic spin polarization in ABA stacking, although the magnetic moments are smaller~\cite{Campetella2020}. Unlike conventional van der Waals magnets with robust local moments, graphene thus realizes stacking-dependent magnetism in an itinerant, weak-moment limit. In this limit, both the magnitude and spatial arrangement of magnetic polarization can be strongly influenced by structural deformation. As an example, our recent tight-binding Hubbard calculations have shown that tensile strain enhances the moments of both ABA and ABC stacking types, whereas increased interlayer separation suppresses them~\cite{Balogh2026}.

ABA and ABC domains can coexist within a single trilayer flake, separated by nanoscale stacking solitons~\cite{Lui2011,Yankowitz2014,Jiang2018,Kandrai2026}. These boundaries are experimentally accessible and can be manipulated in various ways. For instance, perpendicular electric fields can induce their displacement~\cite{Yankowitz2014}, while scanning-probe tips can move, split, or erase them~\cite{Jiang2018}. Across a soliton, the layers slide continuously relative to each other, and along some pathways this changes which atoms of adjacent layers sit on top of each other. This lateral shift can locally transform an antiferromagnetic-like interlayer registry into a ferromagnetic-like one. However, whether this purely geometrical rearrangement triggers an actual magnetic phase reversal leading to domain walls depends critically on how the lattice relaxes. While in-plane tensile and compressive strain directly enhance and suppress the local moments~\cite{Balogh2026}, out-of-plane relaxation adds a geometric effect: stretched layers remain flat, whereas compressed layers corrugate, altering the interlayer separation and further modulating interlayer coupling and moment amplitudes. Consequently, the magnetic response of a stacking soliton cannot be inferred from the homogeneous stacking configurations alone. The key question is therefore how strain and corrugation determine whether a magnetic domain wall forms within a stacking soliton.

Here we combine atomistic structural relaxation with a mean-field tight-binding Hubbard model to resolve the magnetic structure of relaxed ABA-ABC stacking solitons. We consider distinct layer-displacement pathways that generate different combinations of local stacking, in-plane strain, and out-of-plane corrugation. We find that strain and corrugation change the size of the moments in every soliton, governing magnetic reconstruction at three levels. First, tensile strain intrinsically amplifies local moments and stabilizes magnetism across a wider range of stackings, whereas compressive strain suppresses them. Second, tensile strain accompanies nearly flat, tightly coupled soliton boundaries, while compressive strain induces out-of-plane corrugation that partially decouples the layers. Third, along certain displacement pathways, intermediate ABB-like configurations emerge, exhibiting enhanced local magnetic moments. This observation is consistent with the stronger magnetism also observed in homogeneous ABB stacking. This intermediate ABB-like geometry furthermore brings parallel spins into alignment between adjacent layers, despite the antiferromagnetic ordering of the homogeneous domains. Crucially, this geometrical rearrangement does not necessarily produce a magnetic reversal. 
This only happens in flat, strongly strained solitons, where the layers remain tightly coupled, leading to the formation of a magnetic domain wall within the structural one. Our results demonstrate that the interplay between in-plane strain and out-of-plane corrugation governs whether a structural soliton nucleates a magnetic domain wall.

\section{Model and Methods}\label{sec:methods}

\subsubsection{Atomistic structural relaxation}

\begin{figure*}[ht!]
  \centering
  \includegraphics[width=\textwidth]{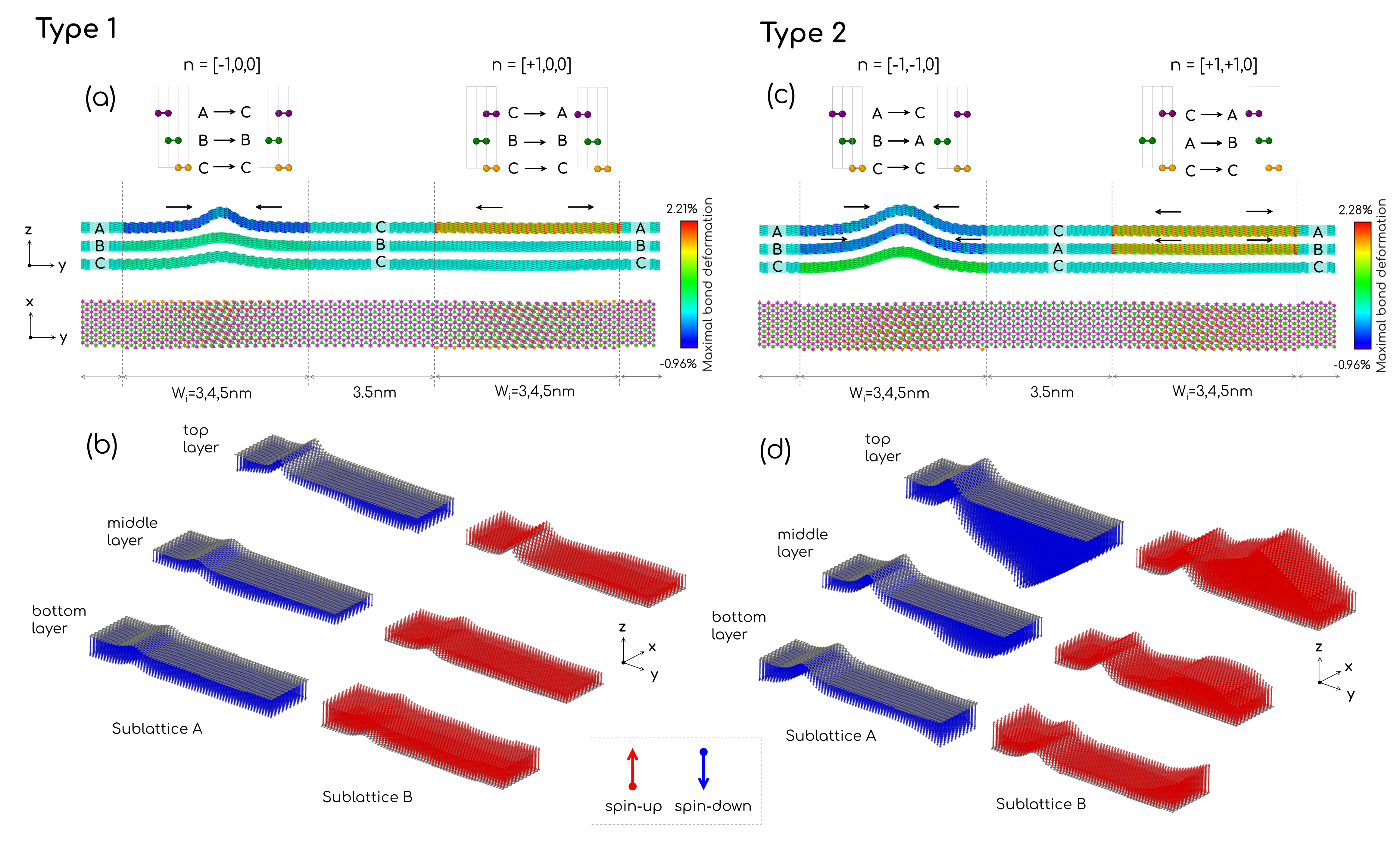}
  \caption{\textbf{Structural and magnetic properties of Type 1 and Type 2 stacking solitons.} (a,c) Layer-displacement schemes (top) and relaxed geometries (side and top views) for Type 1 and Type 2, respectively; the schemes indicate the displacement vectors and stacking positions across the ABC-ABA and ABA-ABC transitions. Atoms are colored by local bond deformation: dark blue, compression; yellow to red, tension. (b,d) Layer- and sublattice-resolved magnetic moments from self-consistent TB+$U$ calculations for 5-nm width solitons. Red and blue arrows denote positive and negative spin polarization, with lengths proportional to the local moment. Both configurations retain the original sublattice spin orientations.}
  \label{fig:type12}
\end{figure*}

\begin{figure*}[ht!]
  \centering
  \includegraphics[width=\textwidth]{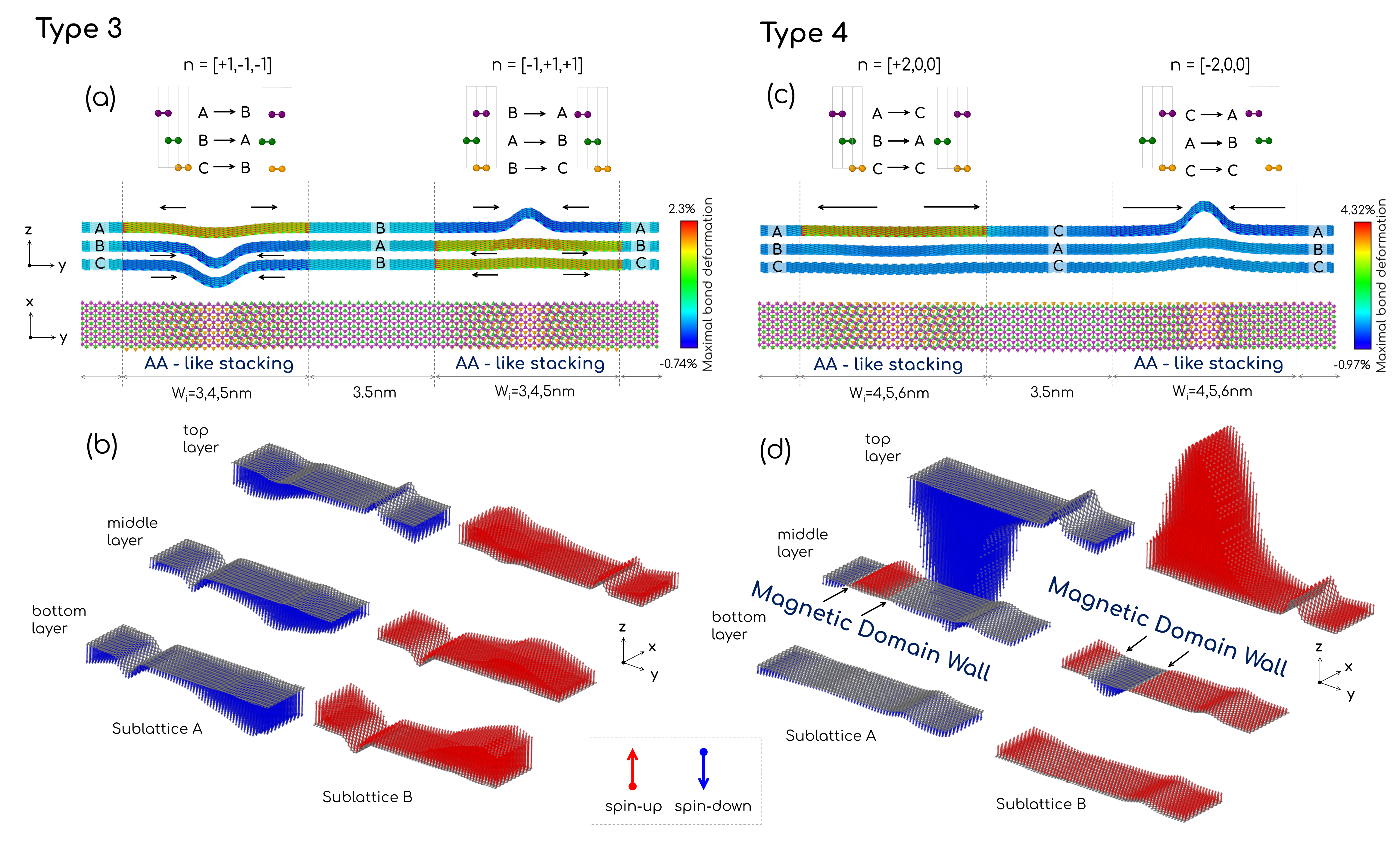}
  \caption{\textbf{Structural and magnetic properties of Type 3 and Type 4 stacking solitons.} (a,c) Layer-displacement schemes and relaxed geometries for Type 3 and Type 4, respectively; both pathways pass through ABB-like regions. Color scale as in Fig.~\ref{fig:type12}. (b,d) Layer- and sublattice-resolved magnetic moments for 5-nm wide solitons.; arrows as in Fig.~\ref{fig:type12}. Type 3 retains the original spin orientations. At the strongly strained, nearly flat first boundary of Type 4, the middle-layer sublattice polarization reverses locally, forming a pair of magnetic domain walls, as indicated by the arrows. Moment arrows for Types 1-3 (Figs.~\ref{fig:type12} and \ref{fig:type34}) are drawn with a threefold larger scale factor than for Type 4.}
  \label{fig:type34}
\end{figure*}

Soliton geometries were obtained by molecular statics in LAMMPS~\cite{Thompson2022}, using the LCBOP potential~\cite{Los2003} within each layer and the registry-dependent DRIP potential~\cite{Wen2018} between layers. Each system is an elongated, free-standing trilayer strip, periodic along the transverse armchair ($x$) direction. Along the longitudinal zigzag ($y$) direction the stacking follows an ABC-ABA-ABC sequence, so that a central ABA domain is enclosed by two stacking solitons (Figs.~\ref{fig:type12} and \ref{fig:type34}). Starting from a flat ABC trilayer, the first soliton is created by a spatially varying in-plane displacement of one or more layers. The second soliton applies the opposite displacement and restores ABC stacking. We consider four displacement pathways (Types 1-4, defined in Sec.~\ref{sec:solitons}). For Types 1-3 we use nominal soliton widths $W=3$, 4 and 5~nm, where $W$ is the width of the region in which atoms are free to relax. For Type 4, we use $W=5$ and $6$~nm because of its larger strain. Structures are labeled T$\alpha$W$\beta$; for example, T2W4 denotes Type 2 with $W=4$~nm. During conjugate-gradient minimization, atoms in the homogeneous ABC and ABA domains are held fixed. This pins the prescribed stackings and prevents the system from relaxing into the energetically favored Bernal stacking. Atoms within the soliton regions relax freely in all three directions. The imposed displacements therefore act as a local source of strain: stretched layers stay nearly flat, whereas compression is partly released by out-of-plane corrugation. Construction parameters, simulation-cell dimensions and the strain and corrugation analysis are given in Appendix~\ref{app:geometry}.

\subsubsection{The tight-binding+U model}
To study the magnetic properties of the ABC–ABA solitons, we use a tight-binding (TB)
Hamiltonian extended with an on-site Hubbard interaction, treated within the mean-field
approximation:
\begin{equation}
 \hat{H}_{\mathrm{MF}} = \hat{H}_{\mathrm{TB}}
+ U\sum_{i,\sigma}\langle n_{i\sigma}\rangle\, n_{i\bar{\sigma}}
- U\sum_{i}\langle n_{i\uparrow}\rangle\langle n_{i\downarrow}\rangle.
\end{equation}
The TB Hamiltonian of multilayer graphene is the sum of in-plane and interlayer terms,
\begin{equation}
    \hat{H}_{\mathrm{TB}} = \hat{H}_{\mathrm{TB}}^{\text{in-plane}}
    + \hat{H}_{\mathrm{TB}}^{\text{interlayer}},
\end{equation}
where the in-plane part includes hopping up to third-nearest neighbors within each layer,
and the interlayer hopping is described by a Slater–Koster parametrization. The hopping parameters are fitted to density functional theory (DFT)
calculations for strained lattices and varying interlayer distances. Details of the hopping construction and the
fitting procedure are given in Appendix~\ref{app:model}.
The Hubbard parameter $U = 5.84~\mathrm{eV}$ was determined in our previous work~\cite{Balogh2026} by fitting the magnetic moments of homogeneous ABC- and ABA-stacked trilayer graphene to hybrid-functional DFT calculations~\cite{Pamuk2017,Campetella2020}. In the TB+U calculations, the soliton geometries relaxed with LAMMPS are treated with periodic boundary conditions. To
separate the solitons from their periodic images, each supercell is extended by a 15-nm-wide region of ideal ABC stacking in which the magnetic moments reach their bulk values. The mean-field Hubbard iteration is started from an antiferromagnetic spin
configuration with initial moments of $\pm 1~\mu_\mathrm{B}$ on atoms with even and odd
indices, respectively. Calculations started from 15 random initial spin densities converge
to the same solutions. All calculations are performed using the \textsc{sisl}~\cite{sisl} and \textsc{hubbard}~\cite{hubbard_code,hubbard1,hubbard2} codes, further details are given in Appendix~\ref{app:model}.

\section{Magnetic reconstruction across stacking solitons}\label{sec:solitons}

We consider four types of stacking solitons connecting rhombohedral (ABC) and Bernal (ABA) trilayer graphene. In each system, an ABA region is confined between two ABC domains. This requires two consecutive stacking transitions, generated by opposite in-plane displacements of the graphene layers. The second displacement reverses the first, restoring the original ABC stacking. As a result, a layer compressed at the first boundary is stretched at the second, and vice versa. We label each pathway by the displacement vector $\mathbf{n}=(n_T,n_M,n_B)$, which gives the lateral shifts of the top, middle, and bottom layers in units of the carbon-carbon bond length: $\mathbf{n}=(-1,0,0)$ for Type 1, $(-1,-1,0)$ for Type 2, $(+1,-1,-1)$ for Type 3, and $(+2,0,0)$ for Type 4. As illustrated by the top view geometries in Fig.~\ref{fig:type12}, Type 1 and Type 2 never pass through an intermediate ABB stacking, i.e., a configuration with AA registry between two adjacent layers. In contrast, Type 3 and Type 4 both traverse this configuration (Fig.~\ref{fig:type34}).

The opposite displacements produce markedly different structural responses at the two boundaries. In the side views of Figs.~\ref{fig:type12}(a) and \ref{fig:type12}(c), the graphene layers are colored according to their local strain. Dark blue indicates compression, while yellow to red represents tensile strain. Compressed layers develop pronounced out-of-plane corrugation, whereas stretched layers remain nearly flat. Crucially, the stacking boundaries remain magnetically polarized and the local moments closely follow this deformation [Figs.~\ref{fig:type12}(b) and \ref{fig:type12}(d)]. Tensile strain enhances the magnetic moments in the affected layers, visibly in the stretched top layer of Type 1 [Fig.~\ref{fig:type12}(b)] and even more strongly in the displaced top and middle layers of Type 2 [Fig.~\ref{fig:type12}(d)]. The compressed, corrugated regions instead show reduced moments. The separate roles of strain and interlayer separation are quantified for homogeneous stackings in Sec.~\ref{sec:homog}.

Despite these variations in magnitude, the spin orientations remain unchanged across both boundaries: within each layer, the A and B sublattices keep their opposite polarizations (Néel order), while the relative magnetic order between adjacent layers is preserved. Structural relaxation thus redistributes the moments but neither Type 1 nor Type 2 develops a magnetic domain wall.

\begin{figure*}[t]
  \centering
  \includegraphics[width=\textwidth]{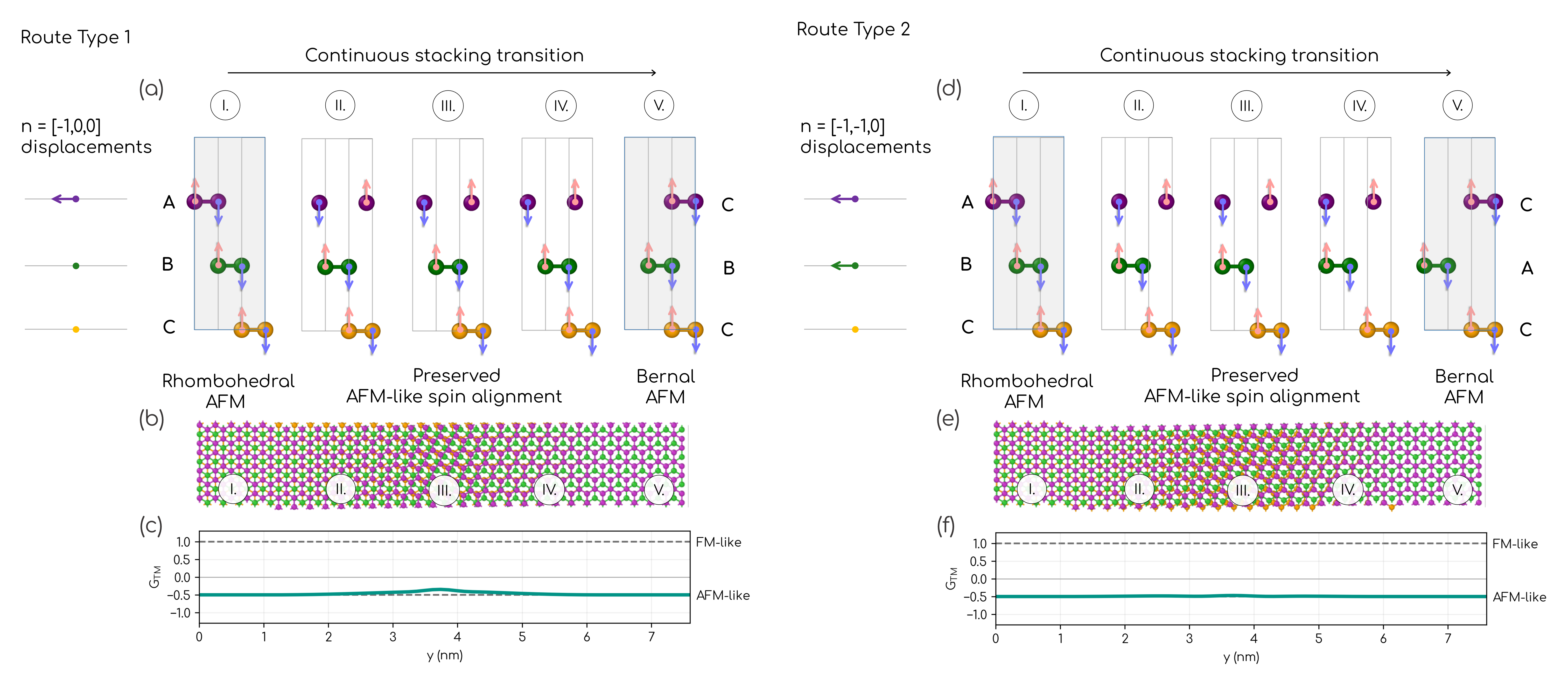}
  \caption{\textbf{Evolution of the interlayer spin registry along the Type 1 and Type 2 stacking pathways.} (a,d) Stacking evolution from ABC to ABA trilayer graphene through five representative configurations (I-V). The displacement vector $\mathbf{n}=(n_T,n_M,n_B)$ gives the lateral shifts of the top, middle, and bottom layers in units of the carbon-carbon bond length (Sec.~\ref{sec:solitons}). Opposite unit moments are assigned to the two sublattices and kept fixed during the displacement. (b,e) Top views of the continuous transitions, with configurations I-V marked. (c,f) Top-middle geometric correlation $G_{\mathrm{TM}}$ computed from the fixed spin pattern; negative (positive) values indicate AFM-like (FM-like) registry. $G_{\mathrm{TM}}$ remains negative along both pathways.}
  \label{fig:registry12}
\end{figure*}

In Type 3 and Type 4 [Figs.~\ref{fig:type34}(a) and \ref{fig:type34}(c)], the stacking transition passes through an intermediate ABB-like region. Although higher in energy than ABA and ABC, ABB (AAB) stacking has been observed in several experiments, both in non-twisted~\cite{XuP2012STM,Kazemi2013} and in twisted trilayer graphene~\cite{Pong2007,Que2015,Biedermann2009, li2022imaging, craig2024local}. In these experiments, however, AA-containing registry appears mainly at the nodes of moiré patterns rather than along extended one-dimensional (1D) defects. A very recent continuum elasticity study of 1D stacking solitons in rhombohedral multilayers predicts that walls passing through AA registry form a distinct class of stationary solutions, next in energy to the lowest-energy saddle-point solitons~\cite{phong2026valley}. Since the two classes cannot be continuously deformed into each other, solitons having AA stacking can persist as metastable configurations. In Type 3 all three layers are displaced, whereas in Type 4 only the top layer moves, by twice the carbon-carbon bond length. As in the previous configurations, the opposite displacements at the two boundaries produce distinct relaxation patterns, with corrugation in the compressed and nearly flat geometries in the stretched layers. The deformation is strongest in Type 4, where the larger displacement produces substantially higher tensile strain. The magnetic responses of the two configurations differ qualitatively [Figs.~\ref{fig:type34}(b) and \ref{fig:type34}(d)]. In Type 3, the moments vary across the boundaries and are reduced in the corrugated regions, but the spin orientations remain unchanged. In Type 4, the strongly stretched top layer at the first boundary develops strongly enhanced moments, and the sublattice spin polarization of the middle layer reverses locally, producing a pair of magnetic domain walls in the self-consistent spin configuration [Fig.~\ref{fig:type34}(d)]. In contrast, no reversal occurs at the second boundary, where pronounced corrugation accompanies the stacking transition. Although both pathways contain ABB-like regions, spin reversal is thus confined to the strongly strained, nearly flat first boundary of Type 4.

\section{Geometric origin of interlayer spin rearrangement}\label{sec:geometric}

\begin{figure*}[t]
  \centering
  \includegraphics[width=\textwidth]{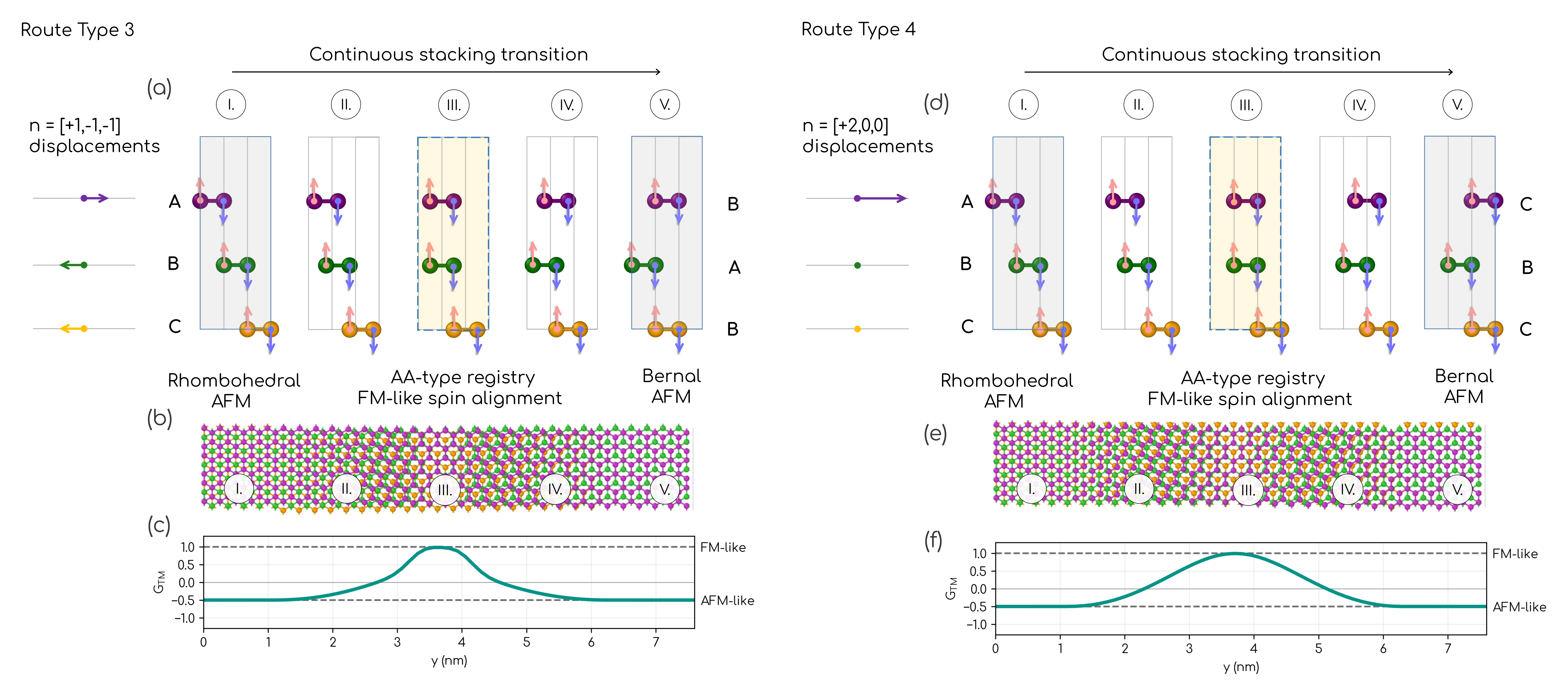}
  \caption{\textbf{Evolution of the interlayer spin registry along the Type 3 and Type 4 stacking pathways.} Panels and conventions as in Fig.~\ref{fig:registry12}. In both pathways, configuration III is ABB-like, with local AA registry between adjacent layers that brings parallel moments on top of each other. (c,f) $G_{\mathrm{TM}}$ changes sign from negative to positive near configuration III.}
  \label{fig:registry34}
\end{figure*}

The previous section showed that different stacking pathways can produce markedly different magnetic responses. While some solitons only modify the magnitude of the local magnetic moments, others also induce magnetic domain walls. To understand the geometric origin of this difference, we examine how the relative spin alignment between adjacent layers changes during the stacking transition. We start from the layer-antiferromagnetic pattern of ABC trilayer graphene (Sec.~\ref{sec:intro})~\cite{XuDH2012,Pamuk2017,Balogh2026,Campetella2020}, represented by opposite unit moments on the two sublattices of each layer, and displace the layers along the four pathways of Sec.~\ref{sec:solitons} while keeping these moments fixed. Any change in the interlayer spin registry along the path is then purely geometric. The resulting continuous displacement pathways are illustrated in Figs.~\ref{fig:registry12} and \ref{fig:registry34}, in which five representative snapshots (I-V) are highlighted between the ABC and ABA stackings for visual clarity.

We quantify the geometric rearrangement with the interlayer geometric correlation $G_{\ell\ell'}(y)$. Each atom is assigned $s_i=+1$ on sublattice A and $s_i=-1$ on sublattice B, independent of its actual moment, and for each layer $\ell$ these values are converted into a continuous field by Gaussian broadening,
\begin{equation}
  g_\ell(x,y)=\sum_{i\in\ell}s_i \exp\left[-\frac{(x-x_i)^2+(y-y_i)^2}{2\sigma^2}\right],
  \label{eq:gtilde}
\end{equation}
where $(x_i,y_i)$ are the atomic positions and $\sigma = 0.5~\AA$ is the Gaussian width (see Appendix~\ref{app:appendix_rest} Fig.~\ref{fig:fig_gauss_2}). The geometric correlation between two adjacent layers $\ell$ and $\ell'$ is defined as the normalized overlap of these fields within a sliding window $\Omega(y) = [0, L_x] \times [y - w/2, y + w/2]$ of width $w = 2.46~\AA$ along the soliton (see Appendix~\ref{app:appendix_rest} Fig.~\ref{fig:fig_gauss_4}). 
For any two real two-dimensional fields $f(x,y)$ and $g(x,y)$, we define their normalized local overlap as 
\begin{equation}
\Lambda_y[f, g] = \frac{\iint_{\Omega(y)} f(x,y')\,g(x,y')\,dx\,dy'}{\sqrt{\iint_{\Omega(y)} f^2(x,y')\,dx\,dy'}\,\sqrt{\iint_{\Omega(y)} g^2(x,y')\,dx\,dy'}}.    
\end{equation}
The geometric correlation between two adjacent layers is then simply: 
\begin{equation}
G_{\ell\ell'}(y) = \Lambda_y[g_\ell, g_{\ell'}].
\label{eq:G}    
\end{equation}

By construction, $G_{\ell\ell'}(y) \in [-1, 1]$, where negative (positive) values indicate an AFM-like (FM-like) registry of the fixed spin pattern.
$G_{\ell\ell'}$ depends only on the atomic positions and sublattice assignments; it carries no information on the actual magnetic coupling or the self-consistent spin configuration.

Along the Type 1 and Type 2 pathways (Fig.~\ref{fig:registry12}), no intermediate configuration produces AA registry between adjacent layers [Figs.~\ref{fig:registry12}(a), \ref{fig:registry12}(b), \ref{fig:registry12}(d), and \ref{fig:registry12}(e)], and the original AFM-like interlayer arrangement is preserved, as is directly seen in the side-view schematics [Figs.~\ref{fig:registry12}(a) and \ref{fig:registry12}(d)]. Accordingly, the geometric correlation calculated between the top and middle layers, denoted $G_{\mathrm{TM}}$, remains negative throughout both transitions [Figs.~\ref{fig:registry12}(c) and \ref{fig:registry12}(f)]. It varies slightly near the soliton center in Type 1 and stays nearly constant in Type 2, where the top and middle layers move together.

Type 3 and Type 4 behave qualitatively differently (Fig.~\ref{fig:registry34}). As illustrated by configuration III in Fig.~\ref{fig:registry34}, both pathways pass through an ABB-like configuration, in which two adjacent layers acquire local AA registry. This rearrangement brings parallel spin moments into alignment between neighboring layers [Figs.~\ref{fig:registry34}(a) and \ref{fig:registry34}(d)]. The same transition is visible in the continuous top view geometries [Figs.~\ref{fig:registry34}(b) and \ref{fig:registry34}(e)]. $G_{\mathrm{TM}}$ correspondingly changes sign from negative to positive [Figs.~\ref{fig:registry34}(c) and \ref{fig:registry34}(f)], marking a local transition from AFM-like to FM-like interlayer registry. This geometric change provides a possible route to create magnetic domain walls, but does not determine whether this occurs. Of the four ABB-like boundaries in Types 3 and 4, only the strongly strained first boundary of Type 4 reverses its spin pattern, resulting in the formation of magnetic domain walls within the layers [as shown in Fig.~\ref{fig:type34}(d)].

\section{Role of stacking, strain and corrugation}\label{sec:homog}

\begin{figure}[t]
  \centering
  \includegraphics[width=\columnwidth]{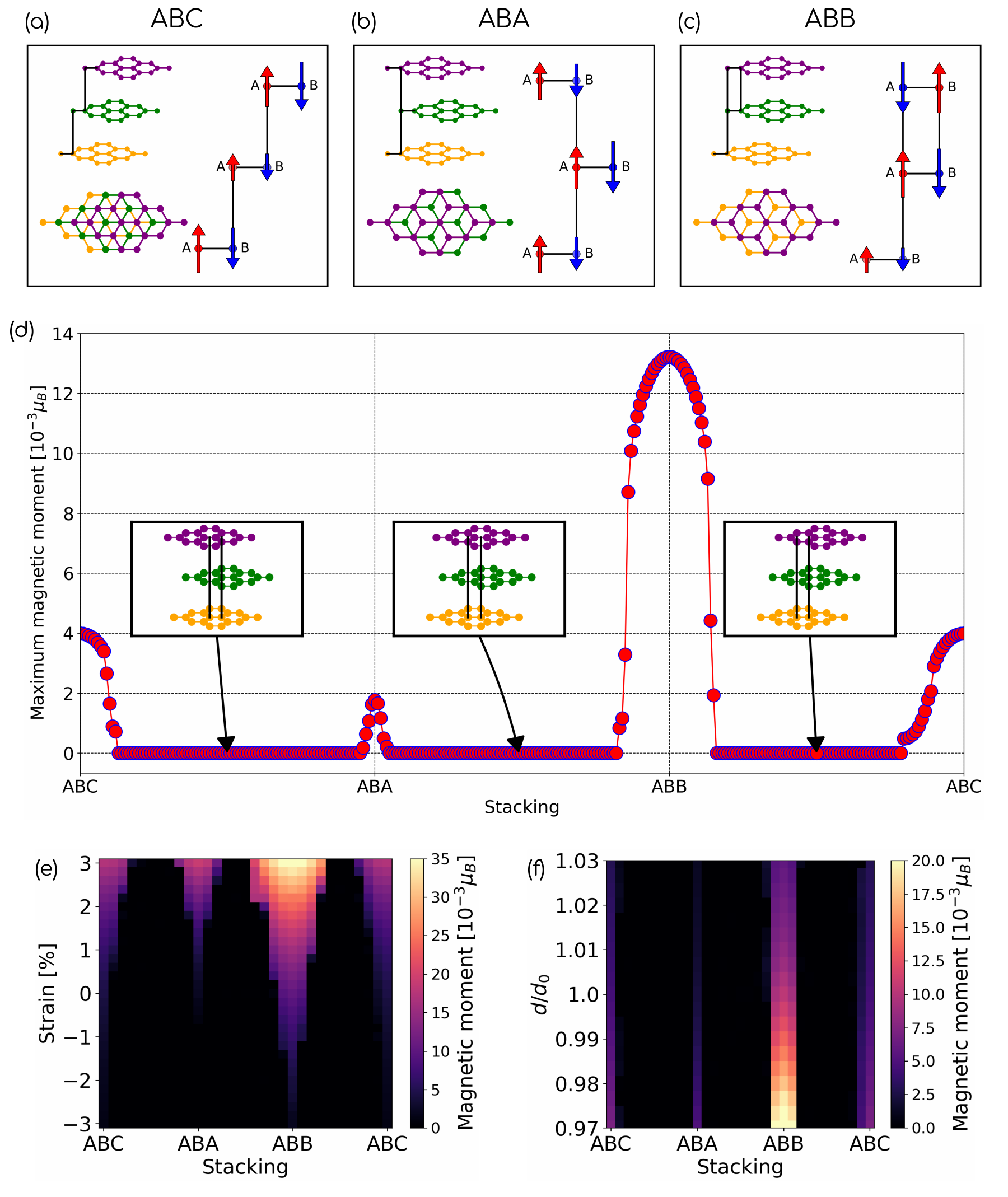}
  \caption{\textbf{Dependence of magnetic moment formation on stacking configuration, in-plane strain, and interlayer separation in homogeneous trilayer graphene.} (a-c) Atomic geometries and self-consistent antiferromagnetic spin configurations of ABC, ABA, and ABB stacking; red and blue arrows denote opposite sublattice polarizations. (d) Maximum local moment as the top layer is displaced continuously through the ABC-ABA-ABB-ABC sequence; insets show representative intermediate configurations. (e) Maximum moment versus stacking configuration and uniform in-plane strain. (f) Maximum moment versus stacking configuration and interlayer separation $d$, relative to the equilibrium distance $d_0$. All moments are from self-consistent TB+$U$ calculations with $U=5.84$~eV and are given in units of $10^{-3}\,\muB$.}
  \label{fig:homog}
\end{figure}

Due to the complicated strain, corrugation and stacking pattern of the solitons, it is convenient to start understanding the magnetism of their building blocks. These blocks are the unit cell of pristine trilayer graphene systems, with periodic boundary conditions in both the $x$ and $y$ directions. We use these homogeneous trilayers unit cell geometries to isolate the roles of stacking, strain, and interlayer separation. We investigated these configurations with the same TB+$U$ model as the solitons, using $U=5.84$~eV~\cite{Balogh2026}, and obtain their self-consistent spin configurations. To map the stacking dependence of the magnetic moments, we displace the top layer continuously through the sequence ABC-ABA-ABB-ABC without relaxing the atomic positions in $x$ and $y$ directions. The maximum magnetic moment [Fig.~\ref{fig:homog}(d)] is concentrated near the high-symmetry stackings, whereas most intermediate configurations show very weak or vanishing polarization. All three high-symmetry stackings, ABC, ABA, and ABB, develop antiferromagnetic spin arrangements, but with considerably different moments [Figs.~\ref{fig:homog}(a)-\ref{fig:homog}(c)]. For the ABC and ABA stackings the maximum magnetic values are $\sim4\times10^{-3}\,\muB$ and $2\times10^{-3}\,\muB$, respectively in good agreement with previous calculations~\cite{Pamuk2017,Balogh2026}. Interestingly, we found ABB shows the strongest response, with a maximum moment of about $13\times10^{-3}\,\muB$.

Magnetism in homogeneous ABB stacking has received far less attention than in ABC and ABA. Despite the reports of TB band structure calculations on ABB trilayer graphene~\cite{Que2015} and investigations of its magneto-electronic spectra~\cite{Do2015Carbon,Do2016PCCP}, its intrinsic magnetic properties have not been studied. ABB-stacked trilayer graphene exhibits three band crossings near the Fermi level around the K point, one at K and two symmetrically on either side (see Appendix Fig.~\ref{fig:ABB_bands}). This gives rise to a large low-energy density of states; a finite
Hubbard $U$ is therefore expected to split these bands. Our TB+$U$ calculation confirms this: the crossings are lifted, a gap opens at the Fermi level, and the two spin-up and spin-down bands split, reflecting the emergence of magnetic moments (Appendix Fig.~\ref{fig:ABB_bands}). The resulting antiferromagnetic state (Fig.~\ref{fig:homog}(c)) is consistent with mean-field Hubbard calculations for AA-stacked bilayer graphene, where the finite density of states at the Fermi level likewise renders the system unstable and a strong on-site Coulomb repulsion stabilizes antiferromagnetic order with each spin antiparallel to all its nearest neighbors~\cite{rakhmanov2012instabilities}.

The homogeneous calculations above omit the structural deformations present in the solitons. First, structural relaxation alters the separation between adjacent layers. Varying the interlayer distance $d$ relative to its equilibrium value $d_0$ along the same stacking sequence [Fig.~\ref{fig:homog}(f)], we find that reducing the separation enhances the moments, particularly near ABB (doubled at $-3\%$), while increasing it strongly suppresses them (halved at $+3\%$), underlining the role of interlayer electronic coupling in moment formation. In the relaxed solitons, compressive strain is partly accommodated by out-of-plane corrugation, which locally increases the interlayer separation and is therefore expected to weaken interlayer coupling and reduce the moments even where the local stacking is favorable.

Second, structural relaxation introduces local in-plane strain. Figure~\ref{fig:homog}(e) shows the maximum moment along the same stacking sequence under uniform in-plane strain. Tensile strain strongly enhances the moments, particularly near ABB, where the maximum exceeds $34\times10^{-3}\,\muB$ at 3\% strain, whereas compressive strain generally suppresses them. Tensile strain also broadens the range of intermediate stackings with nonzero polarization: around ABB, the magnetic region extends progressively further from the high-symmetry stacking as the strain increases, with a weaker broadening near ABA. Tensile strain thus stabilizes moments in stackings that are nearly nonmagnetic without strain.

While these unit-cell calculations clarify how stacking, interlayer separation, and strain individually affect the itinerant magnetism of trilayer graphene, they cannot capture the full magnetic behavior of the solitons. In contrast to the nearly nonmagnetic stackings between ABC-ABA stackings in the homogeneous calculations [Fig.~\ref{fig:homog}(d)], the large-cell relaxed solitons retain finite moments throughout the stacking transition (Secs.~\ref{sec:solitons} and \ref{sec:quant}). A plausible interpretation is lateral magnetic proximity: because the graphene layers remain continuous across the soliton, polarization from the adjacent ABC and ABA domains can extend into the transition region through intralayer coupling, possibly reinforced by local tensile strain [cf.\ Fig.~\ref{fig:homog}(e)]. Therefore, homogeneous configurations can serve as useful building blocks for understanding local trends, but cannot capture the full magnetic physics of the inhomogeneous soliton.

\section{Quantitative analysis of magnetic reconstruction}\label{sec:quant}

\begin{figure*}[t]
  \centering
  \includegraphics[width=\textwidth]{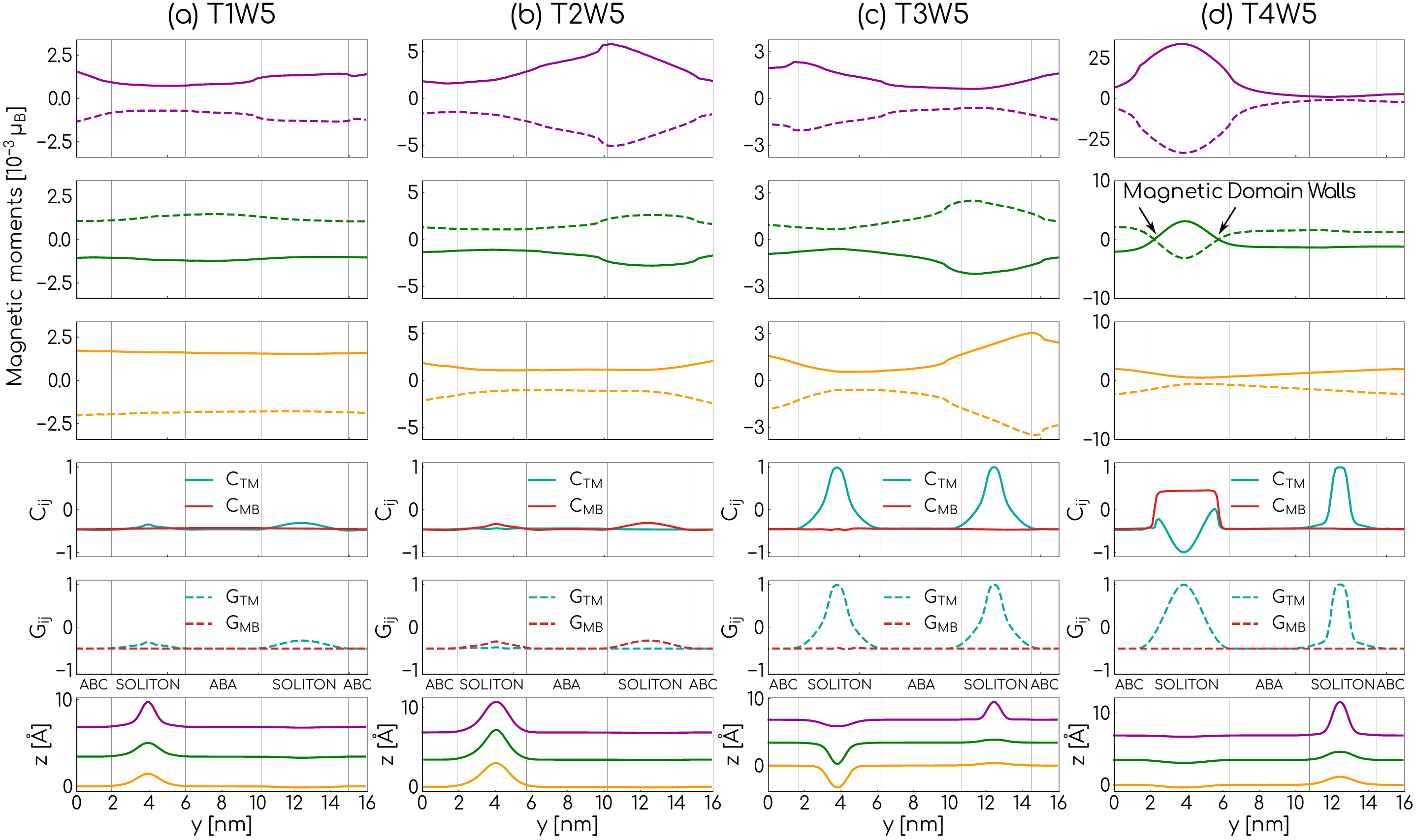}
  \caption{\textbf{Quantitative magnetic reconstruction across relaxed stacking solitons.} (a-d) Layer-resolved profiles for Types 1-4, respectively, for a soliton width of 5~nm. Rows 1-3: magnetic moments of the top (purple), middle (green), and bottom (orange) layers; solid and dashed lines denote the A and B sublattices. Row 4: interlayer magnetic correlations $C_{\mathrm{TM}}$ (cyan) and $C_{\mathrm{MB}}$ (red) from the self-consistent moments. Row 5: geometric correlations $G_{\mathrm{TM}}$ (cyan, dashed) and $G_{\mathrm{MB}}$ (red, dashed) from fixed sublattice assignments. Row 6: relaxed out-of-plane atomic coordinates of the three layers. The ABC and ABA domains and the two stacking boundaries (labeled soliton) are marked on the horizontal axis. In Type 4, arrows mark the magnetic domain-wall pair in the middle layer at the first boundary.}
  \label{fig:profiles}
\end{figure*}

Having established the effects of stacking, strain, and interlayer separation on homogeneous trilayer graphene, we now examine their combined influence in the fully relaxed stacking solitons. Figure~\ref{fig:profiles} shows the layer- and sublattice-resolved moments of the four relaxed solitons for a soliton width of 5~nm, together with the interlayer correlations and the relaxed out-of-plane coordinates.

In Type 1 [Fig.~\ref{fig:profiles}(a)], the top layer is weakened at the corrugated first boundary and enhanced at the stretched, nearly flat second boundary. Type 2 [Fig.~\ref{fig:profiles}(b)] follows the same trend, with the enhancement at the second boundary shared by the top and middle layers reaching $4.5\times10^{-3}\,\muB$ for the top layer moments. In both types, the bottom layer, which experiences only minor strain and corrugation, keeps an almost uniform profile. In Type 2, the top-layer profile is more asymmetric than the middle-layer profile, indicating that the moments also depend on the layer-specific electronic environment.

In Type 3, all three layers deform substantially but differently [Fig.~\ref{fig:profiles}(c)]. At the first boundary, tensile strain enhances the top-layer moments, whereas the middle and bottom layers are weakened where they are compressed and corrugated. At the second boundary the pattern reverses: the compressed, corrugated top layer carries weaker moments, while the flatter, stretched middle and bottom layers are strongly enhanced. The top-layer moments nevertheless remain substantial ($\sim1$-$2\times10^{-3}\,\muB$) even where corrugation considerably increases the top-middle separation that can reach above $+50\%$ [Fig.~\ref{fig:profiles}(c)]. In the relaxed soliton, weakened or vanishing interlayer coupling therefore does not eliminate local magnetic moments. This is in contrast to the homogeneous reference, where increasing the interlayer separation strongly suppresses the moments [Fig.~\ref{fig:homog}(f)]. At separations as large as those between the corrugated top and middle layers in Type 3, the homogeneous system becomes nonmagnetic.

To compare the actual interlayer alignment with the geometric registry, we define the magnetic correlation $C_{\ell\ell'}(y)$ analogously to $G_{\ell\ell'}(y)$ (Sec.~\ref{sec:geometric}), replacing the fixed sublattice values $s_i$ by the self-consistent moments in Eq.~\eqref{eq:gtilde}. The same Gaussian broadening results in a continuous field $m_\ell(x,y)$ and spatial averaging yields 
\begin{equation}
  C_{\ell\ell'}(y)=\Lambda_y[m_\ell, m_{\ell'}].
  \label{eq:C}
\end{equation}
The fourth and fifth rows of Fig.~\ref{fig:profiles} compare $C_{\ell\ell'}$ and $G_{\ell\ell'}$ for the top-middle (TM) and middle-bottom (MB) pairs. Unlike $G_{\ell\ell'}$ that is driven solely by geometric considerations, $C_{\ell\ell'}$ reflects the self-consistent spin configuration and moment amplitudes from the TB+U calculations. When the sign of $C_{\ell\ell'}$ follows that of $G_{\ell\ell'}$, the spin
pattern is set by geometry and no reversal is expected. A magnetic reversal must therefore be confirmed from the sublattice-resolved moments rather than the sign of $C_{\ell\ell'}$ alone, as illustrated by Type 3, where $C_{\mathrm{TM}}$ reverses sign as $G_{\mathrm{TM}}$ without any spin flip.

In Types 1 and 2, both $G_{\ell\ell'}$ and $C_{\ell\ell'}$ remain negative across the transitions [Figs.~\ref{fig:profiles}(a) and \ref{fig:profiles}(b)], meaning that the original AFM-like interlayer alignment persists without changing the sublattice polarization within each layer.

In Type 3, comparing $G_{\ell\ell'}$ and $C_{\ell\ell'}$ reveals that the relaxed moments also follow the alignment of the fixed spin pattern. Specifically, $G_{\mathrm{TM}}$ becomes positive at both boundaries, reflecting the ABB-like registry (Sec.~\ref{sec:geometric}), and $C_{\mathrm{TM}}$ follows it, resulting in FM-like interlayer alignment [Fig.~\ref{fig:profiles}(c)], while the sublattice-resolved moments keep their orientation throughout. Consequently, as in Types 1 and 2, neither spin reversal nor magnetic domain walls appear, even though Type 3 exhibits FM-like interlayer alignment at the boundaries and AFM-like alignment elsewhere. The absence of reversal can be attributed to the pronounced corrugation at the Type 3 boundaries, which weakens the top-middle coupling. The unfavorable FM-like alignment therefore carries little energetic weight, and reversing it would not compensate for the cost of forming magnetic domain walls. This highlights the crucial role of interlayer coupling in enabling spin reversal. The same qualitative trends hold for Types 1–3 at widths of 3 and 4~nm, where the larger strain of the narrower solitons leads to stronger moment enhancement (Appendix~\ref{app:appendix_rest}, Figs.~\ref{fig:t1_extra}-\ref{fig:t3_extra}).

Type 4 responds qualitatively differently [Fig.~\ref{fig:profiles}(d)]. At the first boundary, the ABB-like stacking combined with strong tensile strain produces moments exceeding $30\times10^{-3}\,\muB$ in the nearly flat top layer in good agreement with the strained homogeneous ABB calculations [see Fig.~\ref{fig:homog}(e)]. Unlike in Type 3, the middle layer reverses its sublattice spin polarization locally: the opposite moments on its A and B sublattices change sign twice (see the two crossings in the middle-layer panel of Fig.~\ref{fig:profiles}(d)), forming a pair of magnetic domain walls that enclose a region of reversed antiferromagnetic order. The correlations reflect this reconstruction. Within the reversed region, $C_{\mathrm{TM}}$ becomes negative although $G_{\mathrm{TM}}$ is positive, and $C_{\mathrm{MB}}$ becomes positive although $G_{\mathrm{MB}}$ is negative. The self-consistent state thus no longer follows the spin pattern imposed by geometry: reversing the middle-layer spin pattern restores the ground-state AFM-like top-middle alignment at the expense of creating magnetic domain walls and introducing FM-like middle-bottom alignment.

In homogeneous ABB stacking, AFM-like alignment between neighboring layers is favored over the competing FM-like configuration by an energy of order 1~meV per unit cell at the strain relevant to the Type 4 boundary, about 3\% (see Appendix Fig.~\ref{fig:af_vs_f}). Reversing the middle-layer spin pattern recovers this favorable alignment across the ABB-like region. For a reversed region of roughly 15 unit cells, and assuming a comparable local energy difference throughout, this corresponds to a characteristic energy scale of order 10-15~meV. This is an order-of-magnitude estimate of the energy gain of the AFM configuration, since the local stacking and strain vary across the region and the reversal also changes the middle-bottom alignment. This gain must compete with the cost of forming two magnetic domain walls and of the FM-like alignment introduced between the middle and bottom layers. Within this balance, it is not surprising that the reversal takes place in the middle layer rather than the top layer: because the top layer carries much larger moments, forming magnetic domain walls there would be expected to require a significantly higher energy cost. 
Reversing the bottom layer as well would restore AFM-like middle-bottom alignment but require an additional magnetic domain wall formation. Since both the middle and bottom layers carry smaller moments, the magnetic interaction between them is weaker, and the absence of a bottom-layer reversal suggests that the resulting energy gain does not outweigh this cost in the self-consistent solution. The second boundary of Type 4 provides the decisive contrast. It also contains an ABB-like region with positive $G_{\mathrm{TM}}$, but here pronounced corrugation weakens the interlayer coupling (Sec.~\ref{sec:homog}) and compressive strain directly reduces the moments, which are considerably smaller than at the first boundary, and the sublattice spin orientations remain unchanged. $C_{\mathrm{TM}}$ therefore follows the positive $G_{\mathrm{TM}}$, as in Type 3, and no magnetic domain wall forms. The same behavior is found for Type 4 at a width of 6~nm: magnetic domain walls form at the first boundary despite the smaller strain and the substantially reduced moments of the wider soliton, while no magnetic reversal occurs at the corrugated second boundary (see Fig.~\ref{fig:t4_extra}). We note that the top-layer moments at this 6-nm Type 4 first boundary are comparable to those of the 3-nm Type 3 soliton, which nevertheless shows no reversal due to the strongly corrugated boundaries. Therefore, larger moments alone are not sufficient: spin reversal also requires the strong interlayer coupling of a flat boundary.

\section{Conclusions}\label{sec:concl}

The results presented above answer two questions about itinerant magnetism at stacking solitons in trilayer graphene: how large the local moments are, and whether the spin pattern reverses. The first is controlled mainly by local stacking and in-plane strain. In mean-field Hubbard model, ABB-like registry yields the strongest moments, and tensile strain both amplifies them and extends magnetism to stackings that are nearly nonmagnetic when unstrained. Increased interlayer separation suppresses the moments in homogeneous trilayers, yet in the relaxed solitons substantial moments survive in corrugated regions, plausibly because polarization spreads laterally through the continuous graphene layers. The second question is decided by an energy balance between interlayer alignment and the energy cost of domain-wall formation. Wherever a soliton passes through ABB-like stacking, geometry creates a ferromagnetic-like interlayer registry, but the sublattice spin polarization reverses only where the boundary remains flat and strongly strained, so that large moments and tight interlayer coupling allow the realignment gain to outweigh the domain-wall cost. At corrugated boundaries with the same registry, the original spin pattern survives.

Because strain and corrugation, rather than the stacking pathway alone, select where magnetic domain walls form, the magnetic texture of a soliton may be tunable mechanically. This could be achieved, for example, by substrates or encapsulation that suppress corrugation, or by applied strain. In combination with the use of electric fields and scanning probes to control the positions of solitons~\cite{Yankowitz2014,Jiang2018}, this suggests that stacking solitons could serve as movable hosts for local magnetic textures in graphene and, more generally, in layered materials with stacking-dependent exchange~\cite{Sivadas2018,XuY2022,Song2021}. 
Beyond stacking solitons, the enhanced moments found for ABB-like registry may also be relevant to twisted trilayer graphene, where AAB regions form at the nodes of the moiré pattern~\cite{li2022imaging, craig2024local} and could be probed locally by scanning tunneling spectroscopy. Spin-transport or magnetotransport measurements across individual, strain- or gate-controlled solitons could provide a practical experimental test of these predicted magnetic reconstructions.

\begin{acknowledgments} 
This work was supported by the National Research, Development and Innovation Office (NKFIH) in Hungary, through Grant No. FK-142985, K-146156 and Excellence 151372 and by the Hungarian Academy of Sciences LP2024-17 Lend\"{u}let "Momentum" grant. P.V., Z.T., I. H. and M.Sz. acknowledge support from the János Bolyai Research Scholarship of the Hungarian Academy of Sciences. This project is supported by the TRILMAX Horizon Europe consortium (Grant No. 101159646) and by the DKOP-23 Doctoral Excellence Program of the Ministry for Culture and Innovation from the source of the National Research, Development and Innovation Fund. I.H. was supported by the Alexander
von Humboldt Foundation in the framework of the Research
Group Linkage Programme funded by the German
Federal Ministry of Research, Technology and Space. We acknowledge the Digital Government Development and Project Management Ltd. for awarding us access to the Komondor HPC facility based in Hungary.
\end{acknowledgments}

\appendix

\section{Construction, relaxation, and characterization of stacking-soliton geometries}
\label{app:geometry}

\paragraph*{Construction.}
The initial geometries follow the procedure of Ref.~\cite{Mark2025}, extended here to further displacement pathways and soliton widths. The in-plane lattice constant is 2.46~\AA, the LCBOP equilibrium value. The DRIP equilibrium interlayer distance is approximately 3.43~\AA{} for both ABA and ABC stacking. Layer displacements follow the smooth sigmoid-like profile of Ref.~\cite{Mark2025}. They are applied along an armchair direction at $30^\circ$ to the zigzag ($y$) axis, which gives the solitons a mixed tensile-shear character. The central ABA domain is about 3.5~nm wide in all systems. Together with $W$, this keeps the stacking transitions spatially extended while keeping the self-consistent TB+$U$ calculations tractable.

\paragraph*{Relaxation.}
Calculations were performed with LAMMPS (version 2 August 2023) at fixed simulation-cell dimensions. The transverse length is $L_x=4.26084$~\AA, and the longitudinal length is $L_y=118.08$, 137.76 and 159.90~\AA{} for $W=3$, 4 and 5~nm, respectively. The vertical size of $L_z=106$~\AA{} excludes interactions between periodic images. Relaxation starts from perfectly flat layers with no imposed out-of-plane perturbation, so all corrugation develops during the minimization itself.

\paragraph*{Strain and corrugation.}
Local deformation is measured by the relative change of nearest-neighbor bond lengths,
\begin{equation}
  \varepsilon_{ij}=\frac{d_{ij}-a_{\mathrm{CC}}}{a_{\mathrm{CC}}}\times100\%,
  \label{eq:strain}
\end{equation}
where $d_{ij}=|\mathbf{r}_i-\mathbf{r}_j|$ is the three-dimensional distance between bonded atoms and $a_{\mathrm{CC}}=1.42$~\AA. Positive values denote tension and negative values compression. The bond-strain maps in Figs.~\ref{fig:type12} and \ref{fig:type34} were rendered with OVITO~\cite{Stukowski2010}. Corrugation is the out-of-plane displacement relative to the plane of the corresponding fixed domain, with its sign retained to distinguish upward from downward buckling. Table~\ref{tab:strain_corrugation} lists three quantities for each layer at both solitons (indices 1 and 2): the average strain, the peak strain and the corrugation. The peak strain is the value of largest magnitude, with its sign retained. Two trends stand out. First, widening the soliton spreads the imposed displacement over a longer distance and lowers the tensile strain. Second, corrugation remains the main relief channel for compression at all widths, but how it depends on $W$ varies with the displacement pathway and the resulting interlayer interactions.

\section{The tight-binding and Hubbard model}
\label{app:model}
The TB Hamiltonian for electrons in multilayer graphene can be written as the sum of the in-plane and interlayer Hamiltonians:
\begin{equation}
\hat{\mathrm{H}}_{\mathrm{TB}}=\hat{\mathrm{H}}_{\mathrm{TB},\mathrm{in-plane}}+\hat{\mathrm{H}}_{\mathrm{TB},\mathrm{interlayer}}
\end{equation}
The TB Hamiltonian of a single sheet of graphene considering that electrons can hop between first, second and third nearest neighbors has the following form:
\begin{widetext}
\begin{equation}
\hat{\mathrm{H}}_{\mathrm{TB},\mathrm{in-plane}}=-\gamma_1\sum_{\langle i,j \rangle,\sigma}\left(a^{\dagger}_{i,\sigma}b_{j,\sigma} + \mathrm{H.c.}\right) -\gamma_2\sum_{\langle\langle i,j \rangle\rangle,\sigma}\left(a^{\dagger}_{i,\sigma}a_{j,\sigma} + b^{\dagger}_{i,\sigma}b_{j,\sigma}+ \mathrm{H.c.}\right)-\gamma_3\sum_{\langle\langle\langle i,j \rangle\rangle\rangle,\sigma}\left(a^{\dagger}_{i,\sigma}b_{j,\sigma} + \mathrm{H.c.}\right)
\label{eq:TB_Ham_inplane}
\end{equation}
\end{widetext}
The operators $a^{\dagger}_{i,\sigma}\ (a_{i,\sigma})$ create (annihilate) an electron on sublattice A, site $i$ with spin $\sigma$. The notation is the same for the $b$ operators. $\langle\cdots\rangle$ denotes summing over the first-, $\langle\langle\cdots\rangle\rangle$ denotes summing over the second- and $\langle\langle\langle\cdots\rangle\rangle\rangle$ denotes summing over the third-nearest neighbors. The hoppings have the following form~\cite{gorog}:
\begin{equation}
\gamma_i(r) = \gamma_{i,0}\cdot \mathrm{e}^{-\beta_i\left(\frac{r}{a_{\mathrm{CC}}}-1\right)}
\label{eq:inplane_hopping}
\end{equation}
where the subscript $i=1,2,3$ denotes the first, second and third neighbors, $\gamma_{i,0}$ is the value of the hopping integral in the equilibrium position, $\beta_i$ is the strength of the decay of the hopping integral and $r$ is the distance between the two atoms.
To include the hoppings between the different layers, the following Hamiltonian was used:
\begin{equation}
\hat{\mathrm{H}}_{\mathrm{TB},\mathrm{interlayer}}=\sum_{i,j,\sigma}\gamma_{ij}c^{\dagger}_{i,\sigma}c_{j,\sigma}+\mathrm{H.c.}
\end{equation}
The operators $c^{\dagger}_{i,\sigma},\ (c_{i,\sigma})$ create (annihilate) an electron on site $i$ with spin $\sigma$. Sites $i$ and $j$ are in adjacent layers. The interlayer hopping between atoms at positions $\mathbf{r}_i$ and $\mathbf{r}_j$ has the following form following the work of Slater and Koster~\cite{Slater_Koster}:
\begin{widetext}
\begin{equation}
\gamma_{ij}=\sum_i\left[\left(V_{pp\sigma}\cdot \cos^2(\theta_i)+V_{pp\pi}\cdot \sin^2(\theta_i)\right)\cdot\mathrm{e}^{-\alpha\cdot r_{ij}}\cdot\Theta(\mathbf{r}_{ij})\right]
\end{equation}
\end{widetext}
where $V_{pp\pi}\ \mathrm{and}\ V_{pp\sigma}$ are the Slater-Koster parameters, $\theta_i$ is the angle between the vector pointing from site $i$ to site $j$ and the $z$ direction, $\alpha$ is the inverse of the decay length and $\Theta(\mathbf{r}_{ij})$ is a cut-off function. The values of the tight-binding parameters are given in Table~\ref{tab:tb_params}. These parameters give -3.18~eV for the in-plane nearest neighbor hopping and 0.29~eV for the nearest neighbor interlayer hopping. 
\begin{table}[t]
    \centering
    \caption{Tight-binding and Slater-Koster parameters used in the model. The parameters $\gamma_i$, $V_{pp\sigma}$ and $V_{pp\pi}$ are in eV,  $\alpha$ has a dimension of 1/\AA, and the $\beta_{\gamma_i}$-s are unitless~\cite{Balogh2026}.}
    \label{tab:tb_params}
    \scriptsize
    \begin{tabular}{ccc|ccc|ccc}
        \hline\hline
        $\gamma_0$ & $\gamma_1$ & $\gamma_2$ &
        $\beta_{\gamma_0}$ & $\beta_{\gamma_1}$ & $\beta_{\gamma_2}$ &
        $V_{pp\sigma}$ & $V_{pp\pi}$ & $\alpha$ \\
        \hline
        $-3.18$ & $8.95\times10^{-4}$ & $-0.33$ &
        $3.12$ & $9.22$ & $5.30$ &
        $25.04$ & $-94.09$ & $1.33$ \\
        \hline\hline
    \end{tabular}
\end{table}

To include the electron-electron interaction we extended the Hamiltonian with the Hubbard term~\cite{Hubbard1963}. Therefore the Hamiltonian has the following form:
\begin{equation}
\hat{\mathrm{H}} = \hat{\mathrm{H}}_{\mathrm{TB}}+\sum_{i,\uparrow,\downarrow}U_in_{i\uparrow}n_{i\downarrow}
\end{equation} 
By applying the mean-field approximation: ${n}_{i\uparrow}{n}_{i\downarrow}\approx \langle {n}_{i\uparrow}\rangle{n}_{i\downarrow}+{n}_{i\uparrow}\langle{n}_{i\downarrow}\rangle-\langle{n}_{i\uparrow}\rangle\langle{n}_{i\downarrow}\rangle$, the Hamiltonian gets the following form:
\begin{equation}
    \hat{H}_{\mathrm{MF}} = \hat{H}_{\mathrm{TB}}
+ U\sum_{i,\sigma}\langle n_{i\sigma}\rangle\, n_{i\bar{\sigma}}
- U\sum_{i}\langle n_{i\uparrow}\rangle\langle n_{i\downarrow}\rangle .
\end{equation}
For the self-consistent solution of the TB+$U$ Hamiltonian the Brillouin zone was sampled using a $60\times3\times1$ and a $300\times300\times1$ Monkhorst-Pack grid~\cite{Monkhorst_Pack} for the soliton systems and the unit cell calculations respectively. All calculations were carried out using a temperature of $10^{-5}~\mathrm{eV}\approx0.116~\mathrm{K}$.
The fitting procedure and the computational implementation are described in Ref.~\cite{Balogh2026}. 

\section{Magnetic profiles of the stacking
solitons}
\label{app:appendix_rest}

\begin{figure*}[t]
\centering
\subfloat[T1W3]{\includegraphics[width=0.32\textwidth]{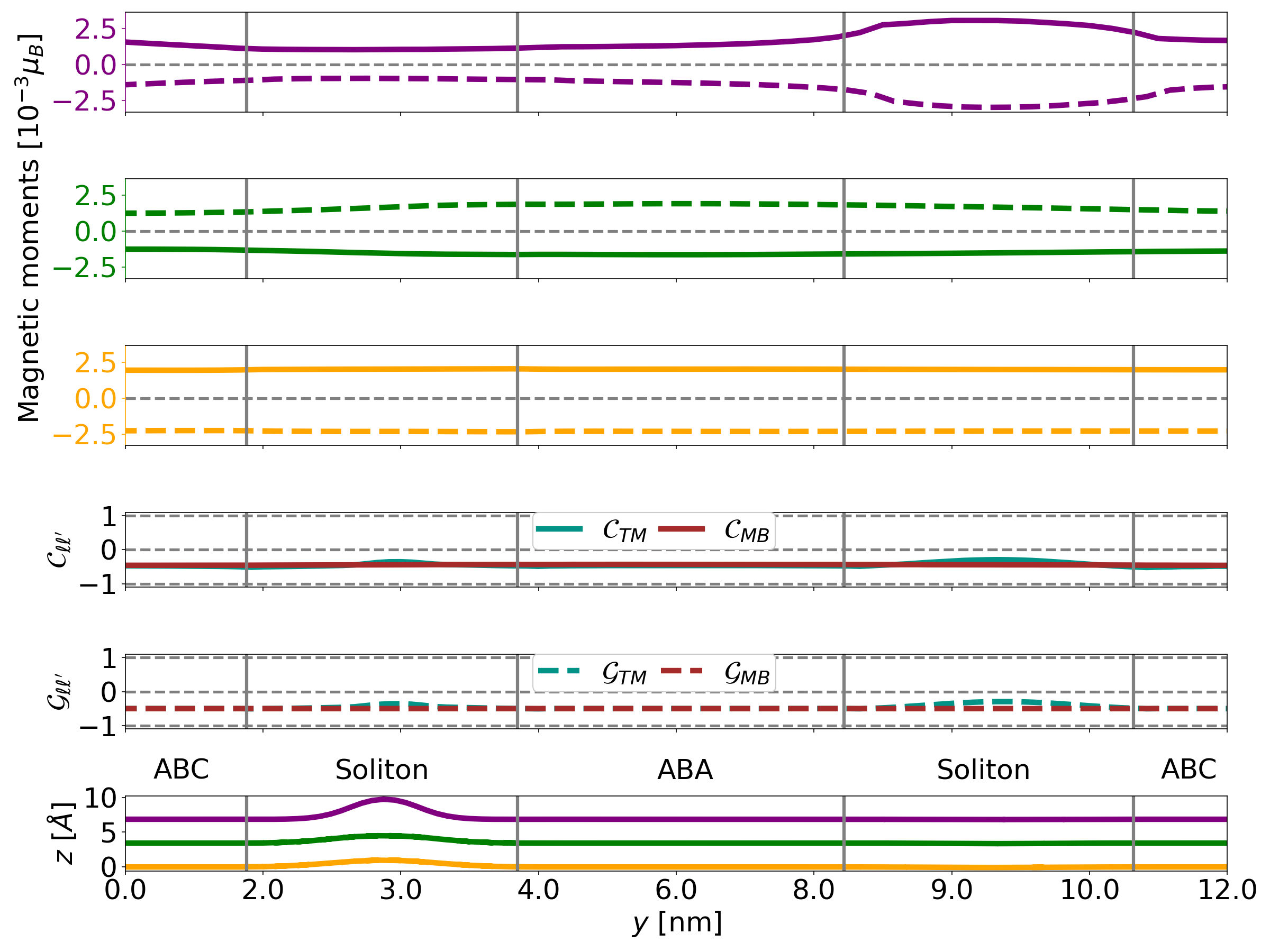}}
\subfloat[T1W4]{\includegraphics[width=0.32\textwidth]{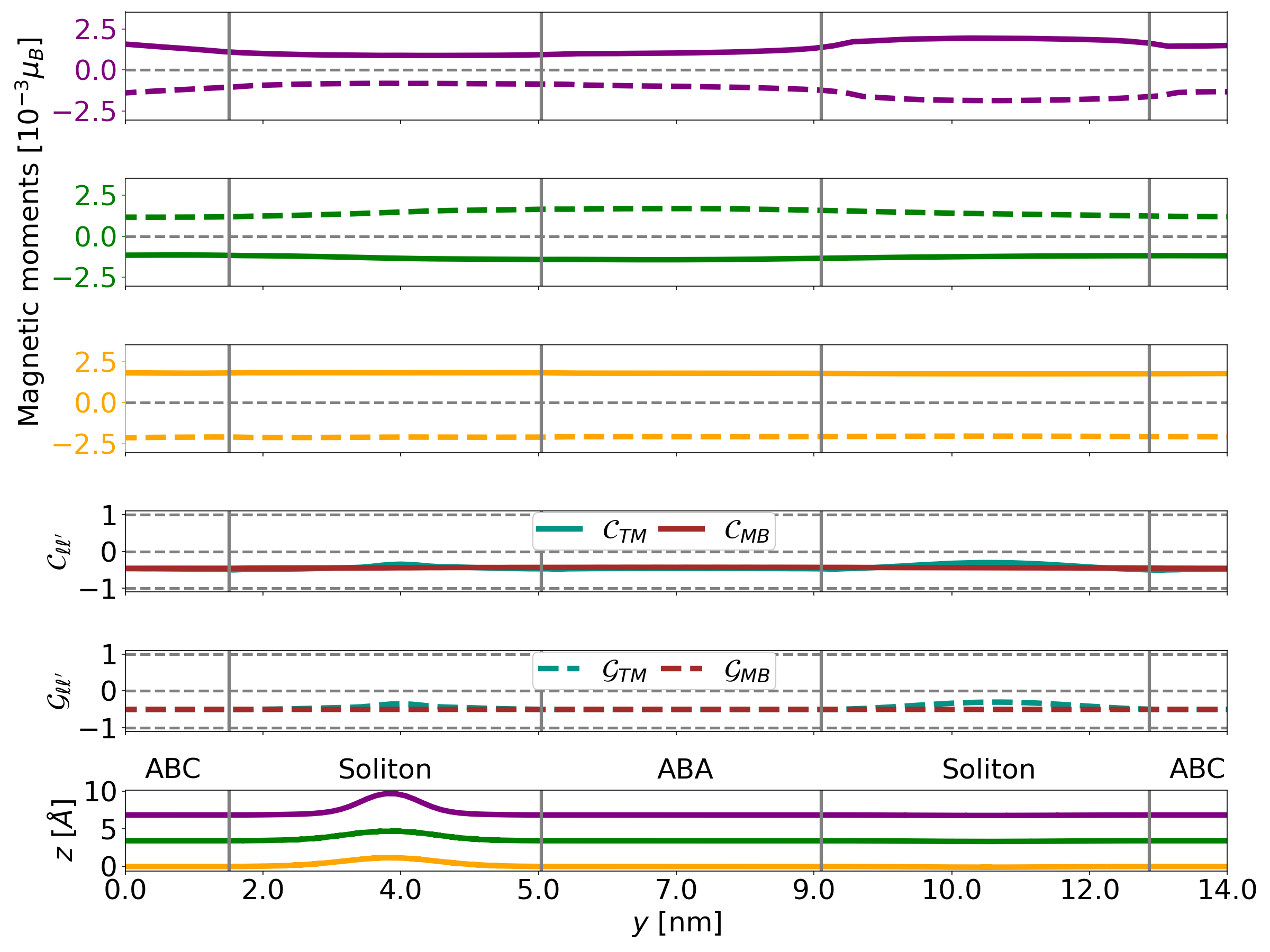}}
\subfloat[T1W5]{\includegraphics[width=0.32\textwidth]{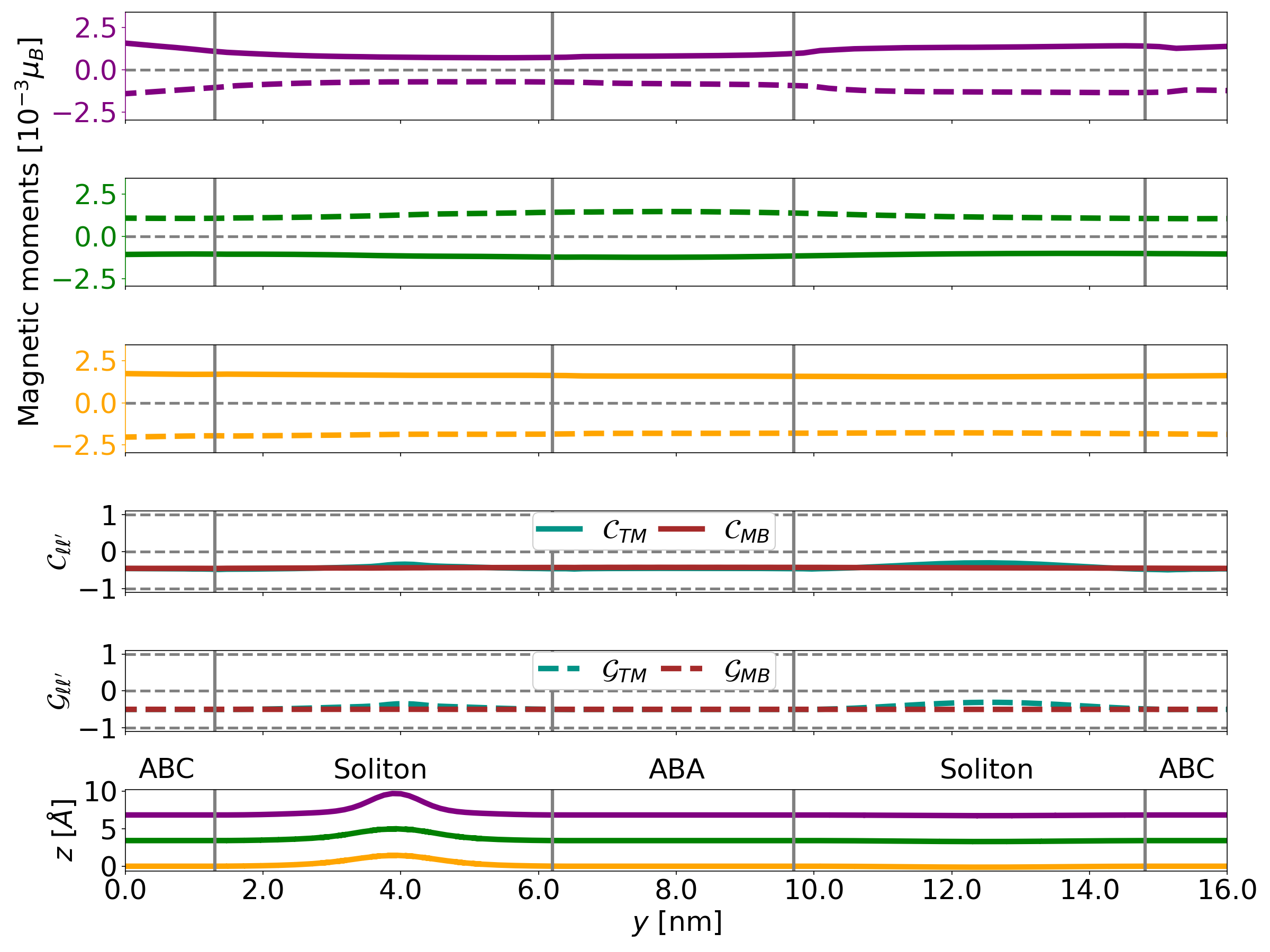}}
\caption{Layer-resolved magnetic profiles of Type 1 solitons with widths of 3, 4, and 5 nm, shown in the same format as Fig.~\ref{fig:profiles}.}
\label{fig:t1_extra}
\end{figure*}

\begin{figure*}[t]
\centering
\subfloat[T2W3]{\includegraphics[width=0.32\textwidth]{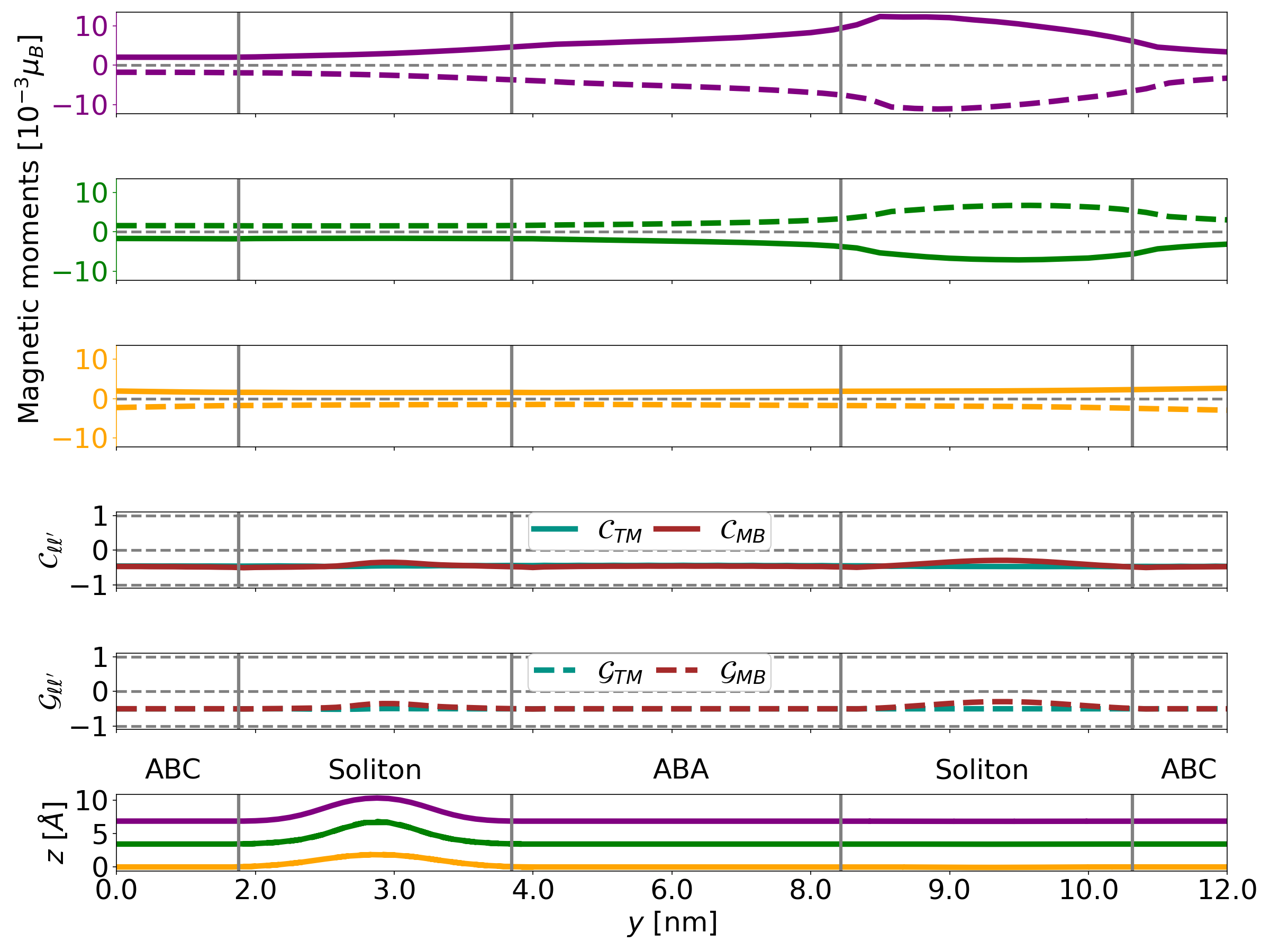}}
\subfloat[T2W4]{\includegraphics[width=0.32\textwidth]{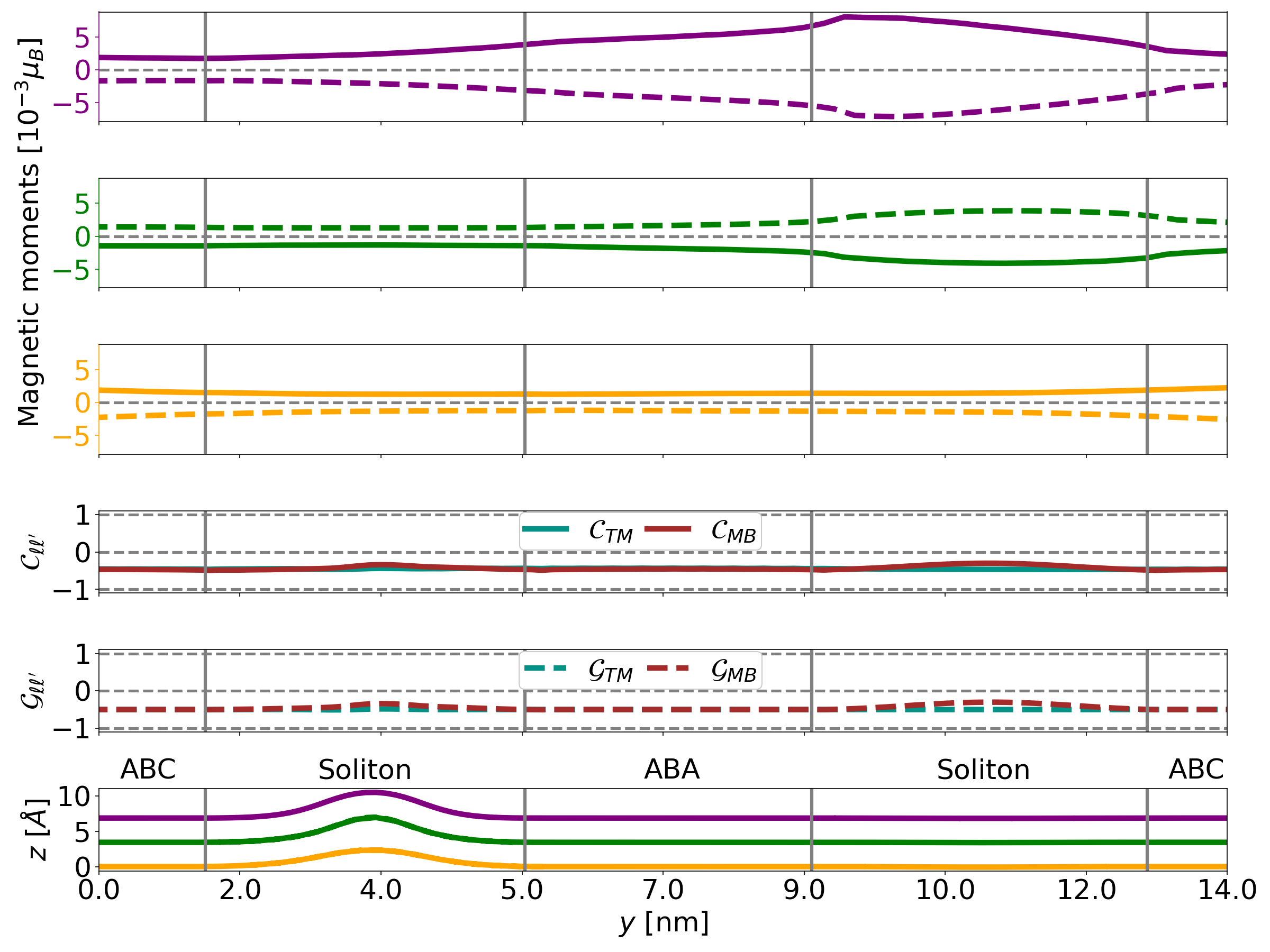}}
\subfloat[T2W5]{\includegraphics[width=0.32\textwidth]{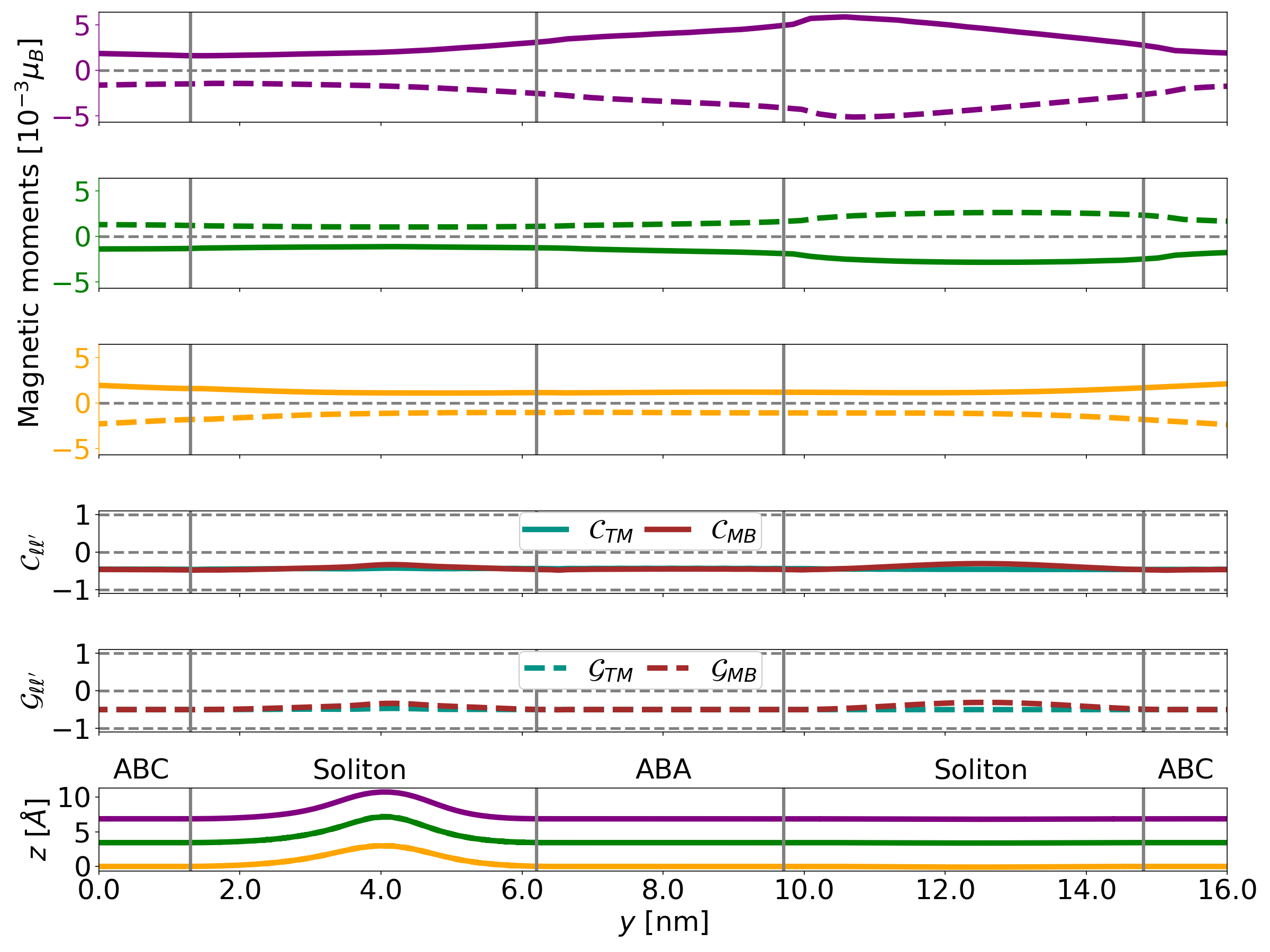}}
\caption{Layer-resolved magnetic profiles of Type 2 solitons with widths of 3, 4, and 5 nm, shown in the same format as Fig.~\ref{fig:profiles}.}
\label{fig:t2_extra}
\end{figure*}

\begin{figure*}[t]
\centering
\subfloat[T3W3]{\includegraphics[width=0.32\textwidth]{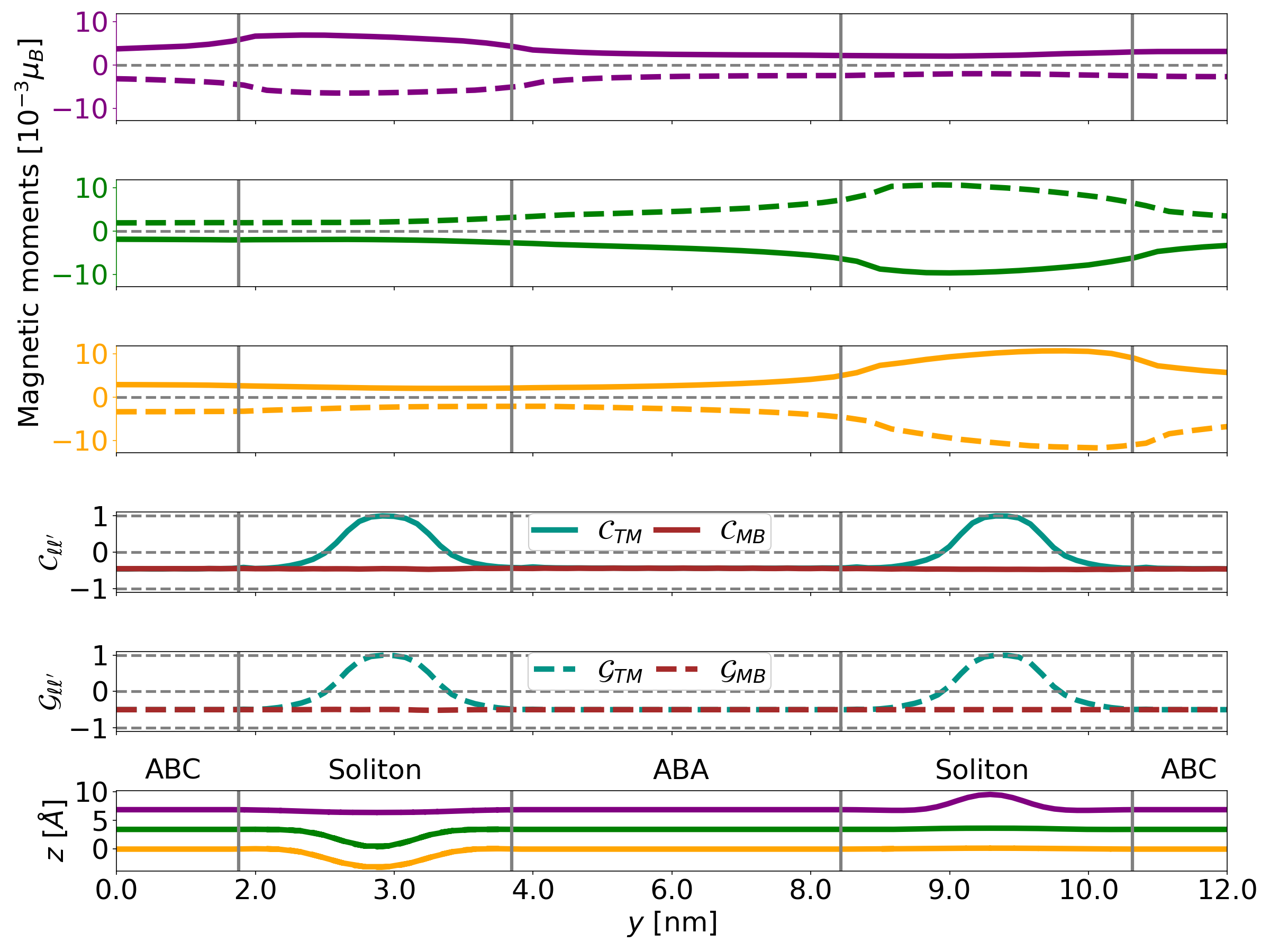}}
\subfloat[T3W4]{\includegraphics[width=0.32\textwidth]{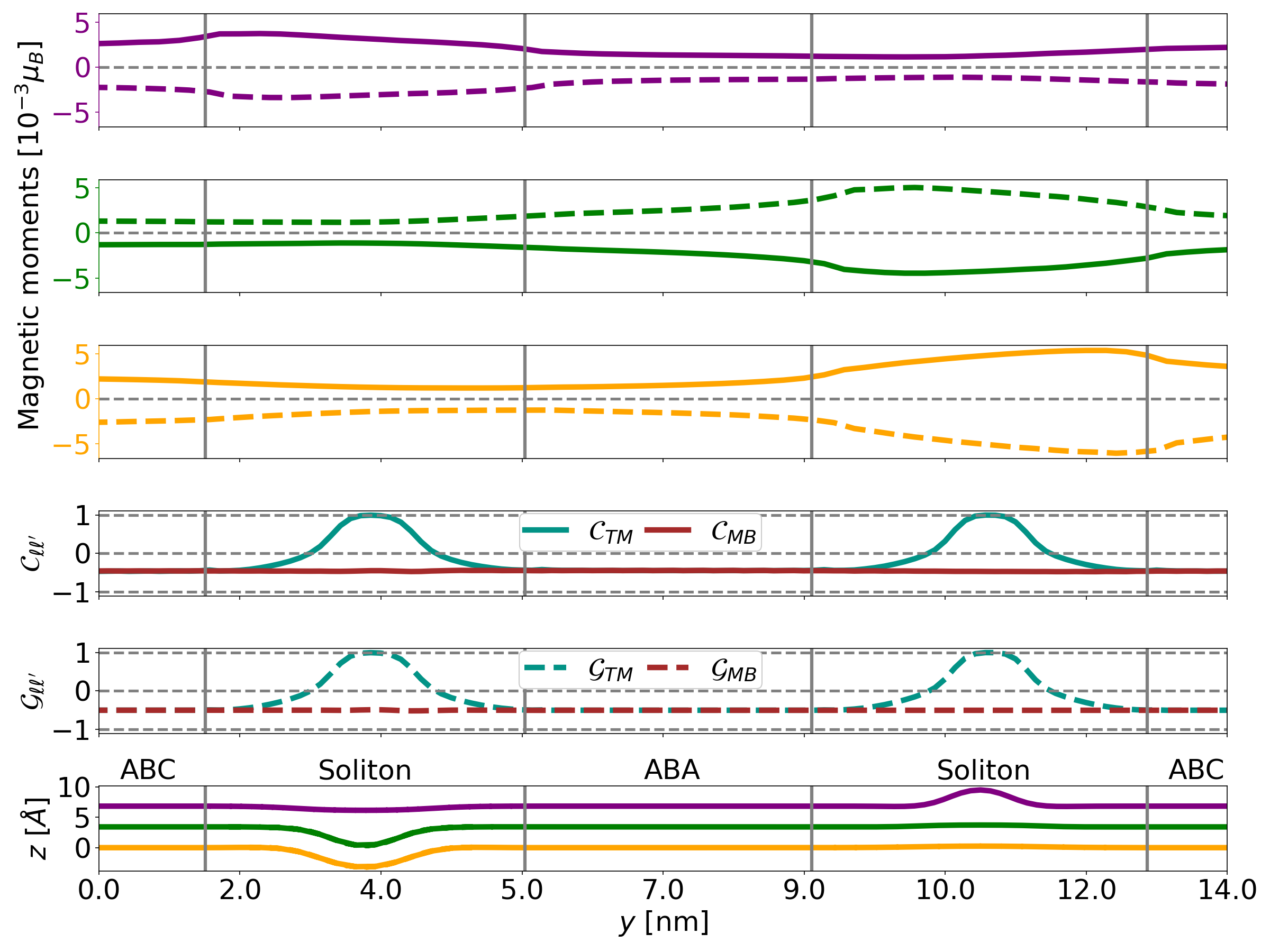}}
\subfloat[T3W5]{\includegraphics[width=0.32\textwidth]{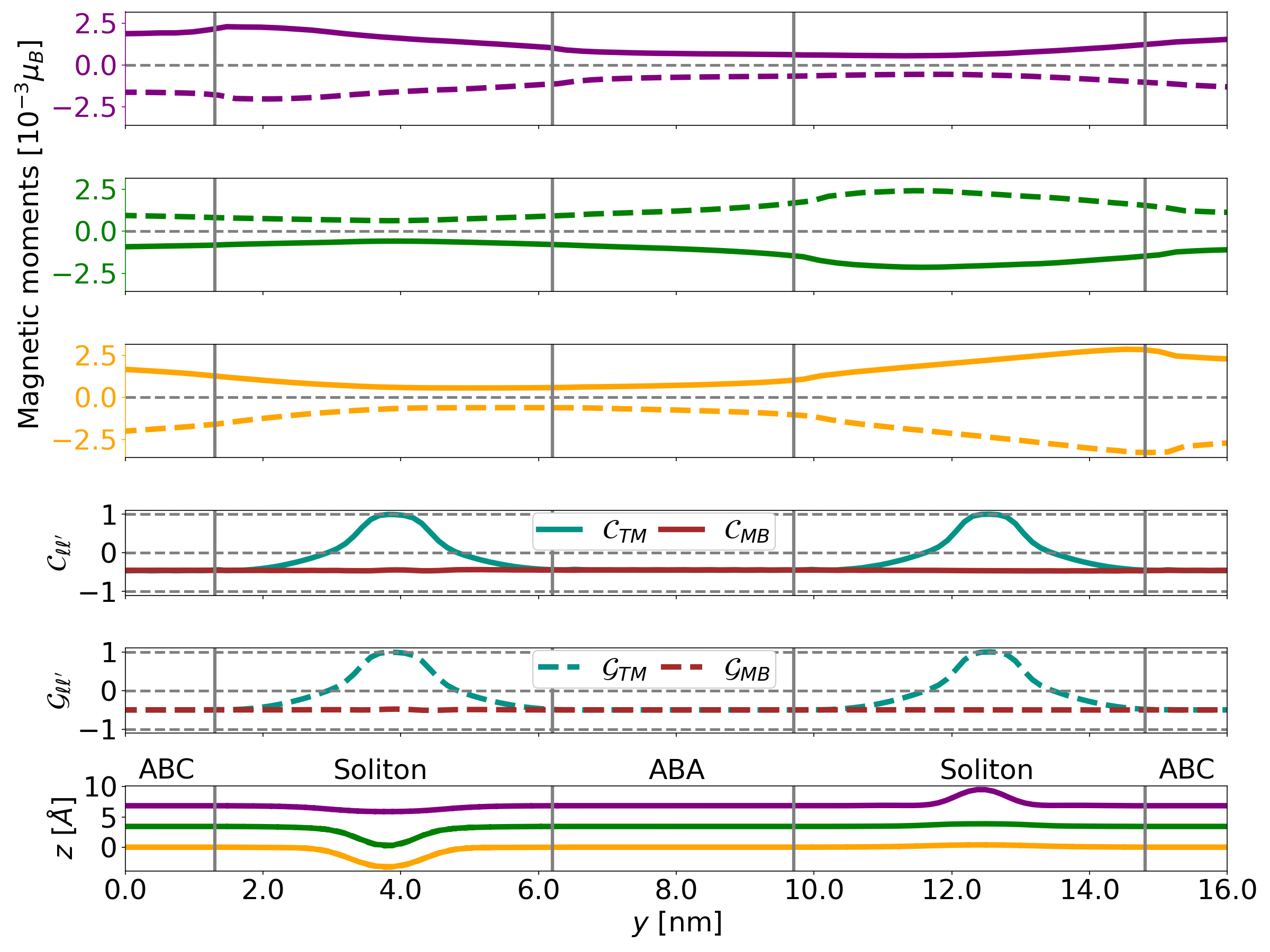}}
\caption{Layer-resolved magnetic profiles of Type 3 solitons with widths of 3, 4, and 5 nm, shown in the same format as Fig.~\ref{fig:profiles}.}
\label{fig:t3_extra}
\end{figure*}

\begin{figure*}[!t]
\centering
\subfloat[T4W5]{\includegraphics[width=0.45\textwidth]{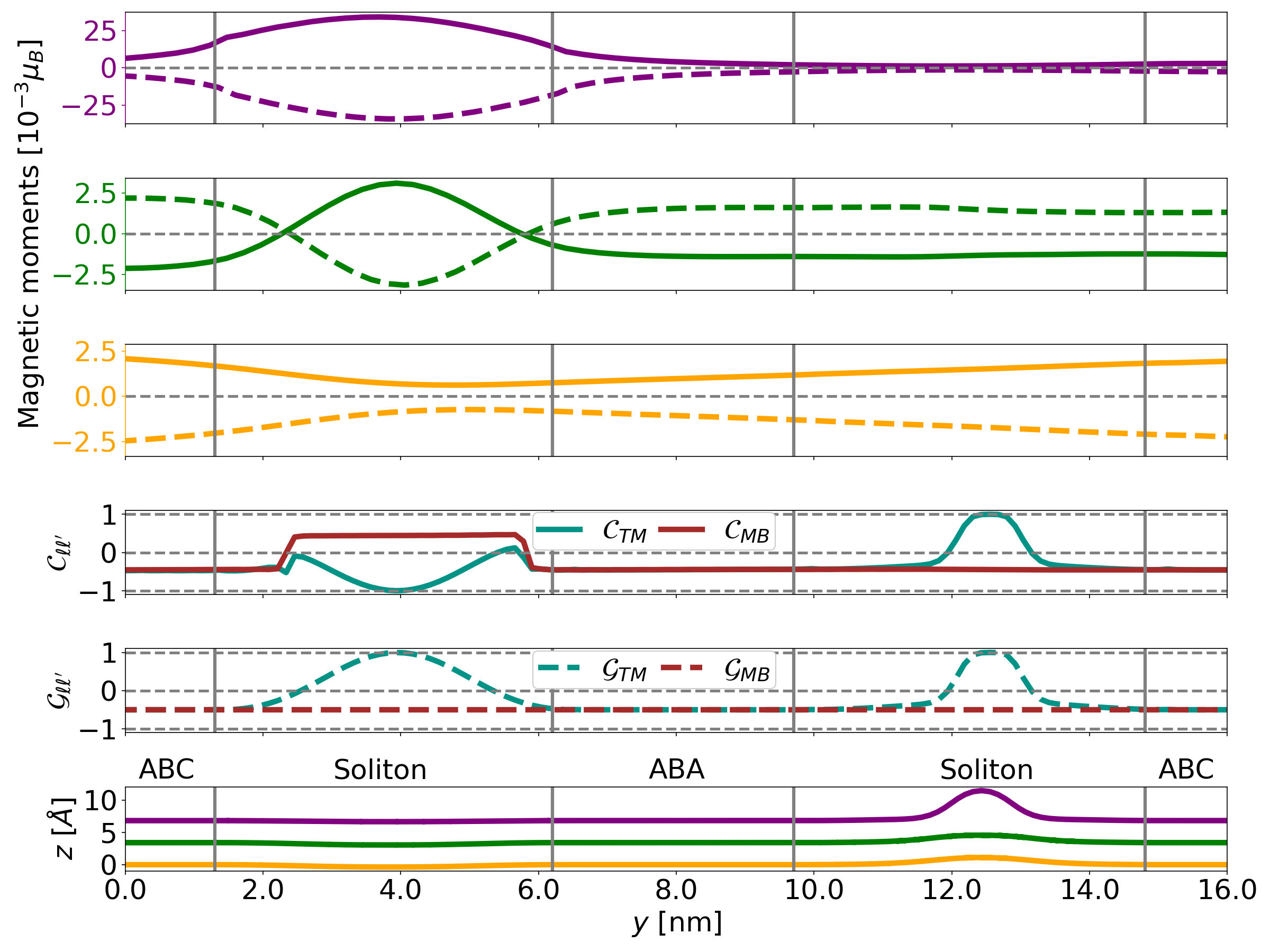}}
\subfloat[T4W6]{\includegraphics[width=0.45\textwidth]{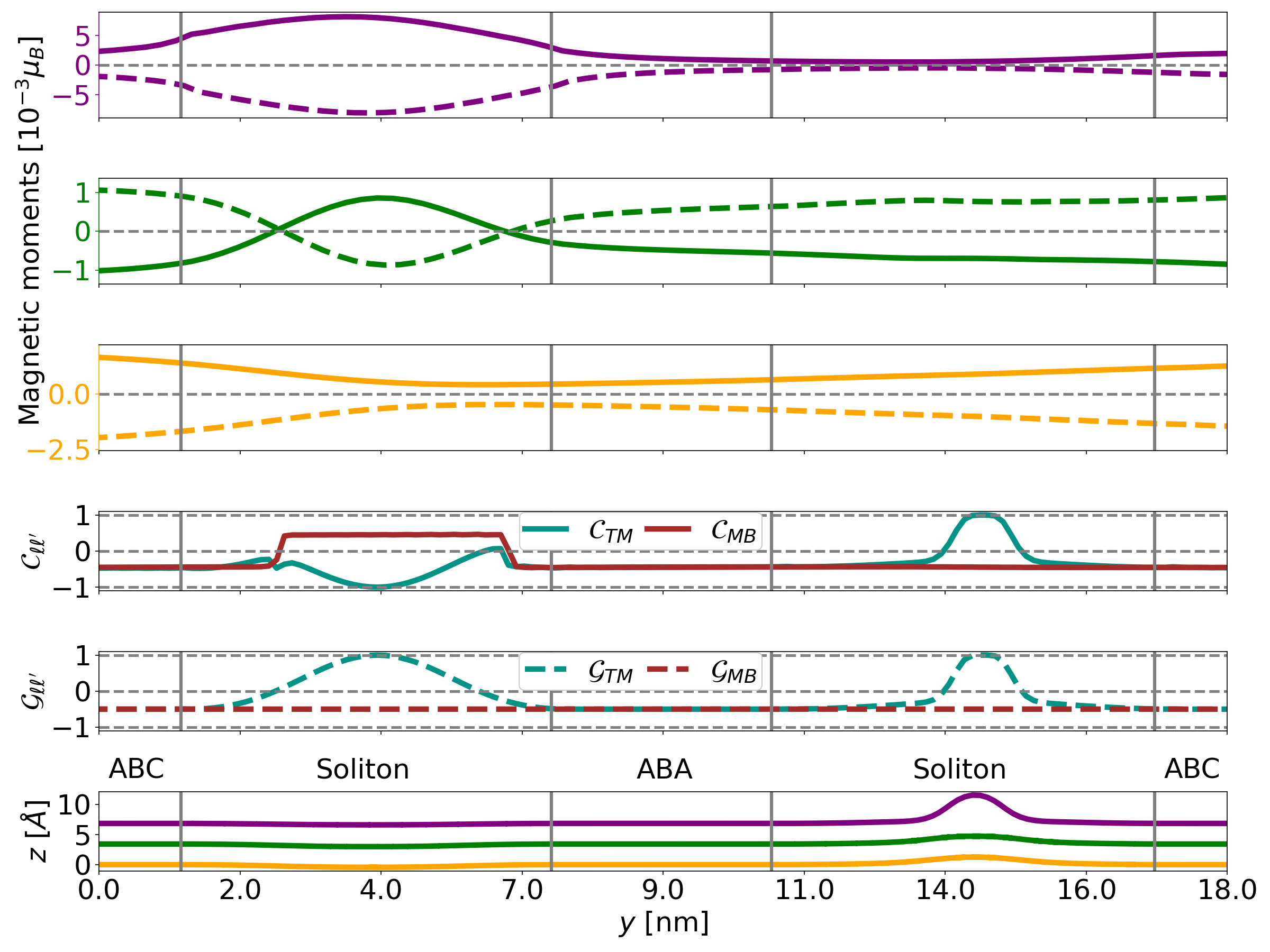}}
\caption{Layer-resolved magnetic profiles of Type 4 solitons with widths of 5 and 6 nm, shown in the same format as Fig.~\ref{fig:profiles}.}
\label{fig:t4_extra}
\end{figure*}

In this Appendix we show that the trends discussed in the main text hold for all
investigated soliton geometries and widths. Figures~\ref{fig:t1_extra}-\ref{fig:t3_extra}
collect the layer-resolved magnetic profiles of Types 1-3 for widths of 3, 4, and 5~nm,
and Fig.~\ref{fig:t4_extra} compares Type 4 at widths of 5 and 6~nm.
Table~\ref{tab:magnetic_moments} lists the maximum, median, average, and standard deviation of the
magnetic moments for all structures. The profiles confirm the following trends.

(i) \textit{Strain.} Tensile strain enhances and compressive strain suppresses the local
moments in all geometries. Since a wider soliton distributes the imposed displacement over
a larger distance, the maximum strain decreases with increasing width (Table~\ref{tab:strain_corrugation}),
and the strongest moment enhancement decreases accordingly. This also holds for Type 4,
where the moments at the strained boundary are considerably smaller at 6~nm than at 5~nm.

(ii) \textit{Corrugation.} Compressed layers relax out of plane, and the resulting increase
in interlayer separation further suppresses the moments of the affected layer. Because the
stacking mismatch is increasingly accommodated by corrugation in wider solitons, this
suppression becomes more pronounced with increasing width.

(iii) \textit{Stacking.}  In both Types 3 and 4, the largest moments appear in the ABB-like regions at all investigated widths, unless the accompanying corrugation weakens
the interlayer coupling. In Type 4, tensile strain further amplifies this enhancement at the flat boundary.

(iv) \textit{Interlayer correlations.} For all widths, Types 1-3 preserve the relative
sublattice spin pattern of the homogeneous domains. In Type 3, $C_{\mathrm{TM}}$ follows
the positive $G_{\mathrm{TM}}$ at both boundaries, and no spin reversal occurs. In contrast, the 6-nm Type 4 soliton develops the same pair of magnetic domain walls in the middle layer as the 5-nm one, although its moments are substantially reduced.

\begin{figure}[!htb]
    \centering
    \subfloat[]{%
        \includegraphics[width=0.47\columnwidth]{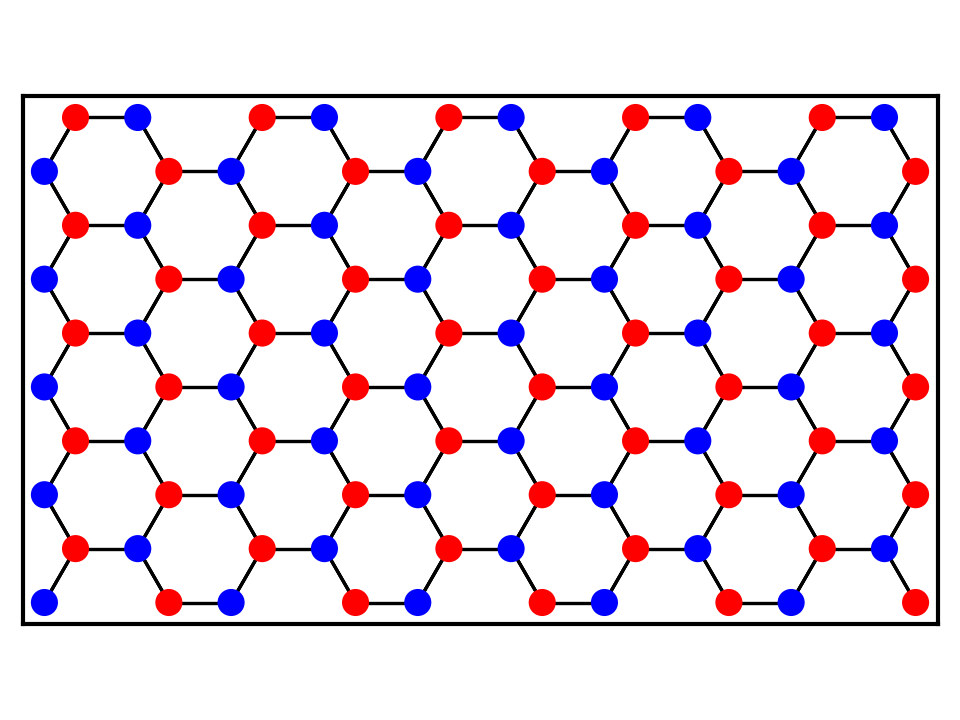}
        \label{fig:fig_gauss_2}}\hfill
    \subfloat[]{%
        \includegraphics[width=0.47\columnwidth]{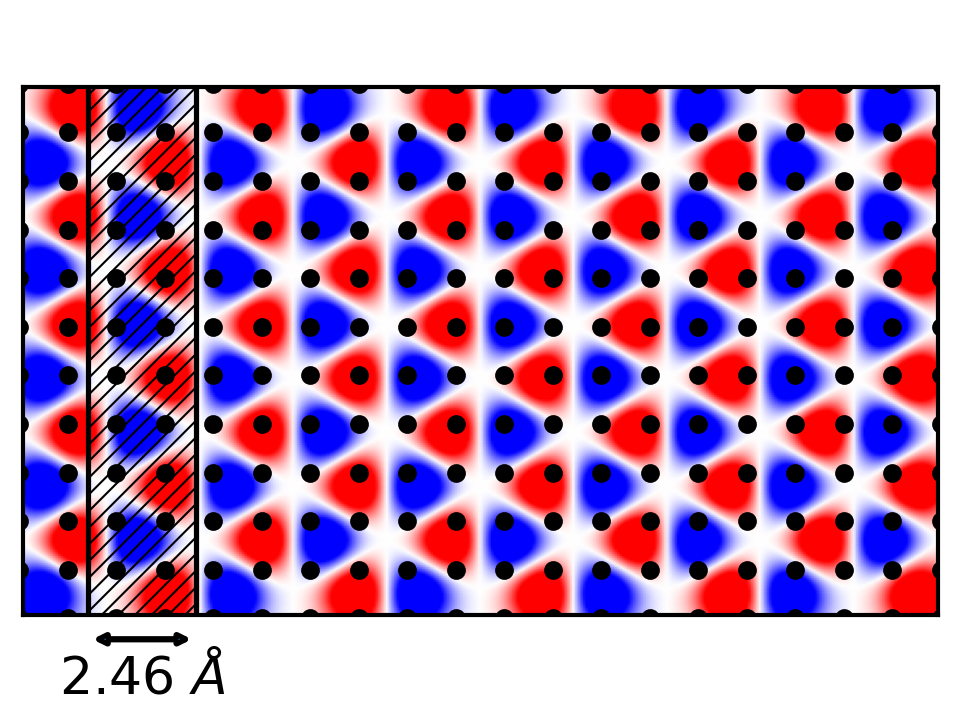}
        \label{fig:fig_gauss_4}}
    \caption{Construction of the interlayer correlation profiles.
      \protect\subref{fig:fig_gauss_2}~Sublattice magnetic moments.
      \protect\subref{fig:fig_gauss_4}~Magnetic moments broadened by Gaussians of width $\sigma$ for the continuous field ${g}_\ell(x,y)$. Integration over a window of width
      $w=2.46$~\AA{} along the soliton applied to obtain geometric correlation $G_{\ell\ell'}(y)$ see in Eq.~\eqref{eq:G}. The same method is applied in the context of the self-consistent magnetic moments for $C_{\ell\ell'}(y)$.
      }
    \label{fig:fig_gauss}
\end{figure}

\begin{figure*}[t!]
  \centering
  \begin{minipage}[t]{0.48\textwidth}
    \centering
    \includegraphics[height=4.9cm]{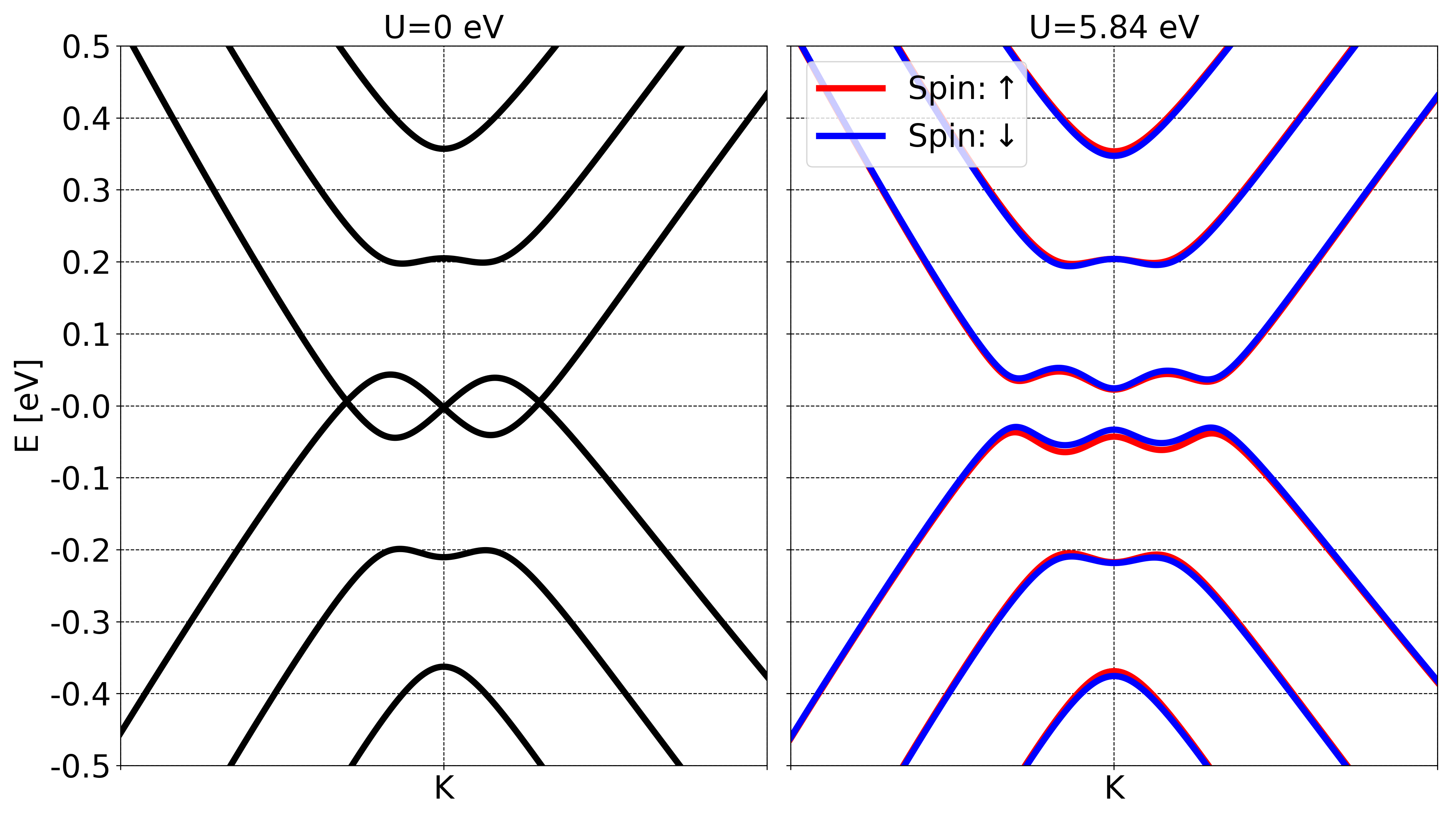}
    \caption{Low-energy band structure of ABB trilayer graphene. Left: non-polarized
      calculation; right: spin-polarized TB+$U$ calculation with $U=5.84$~eV.
      Red (blue) bands belong to the spin-up (spin-down) channel.}
    \label{fig:ABB_bands}
  \end{minipage}\hfill
  \begin{minipage}[t]{0.48\textwidth}
    \centering
    \includegraphics[height=5.5cm]{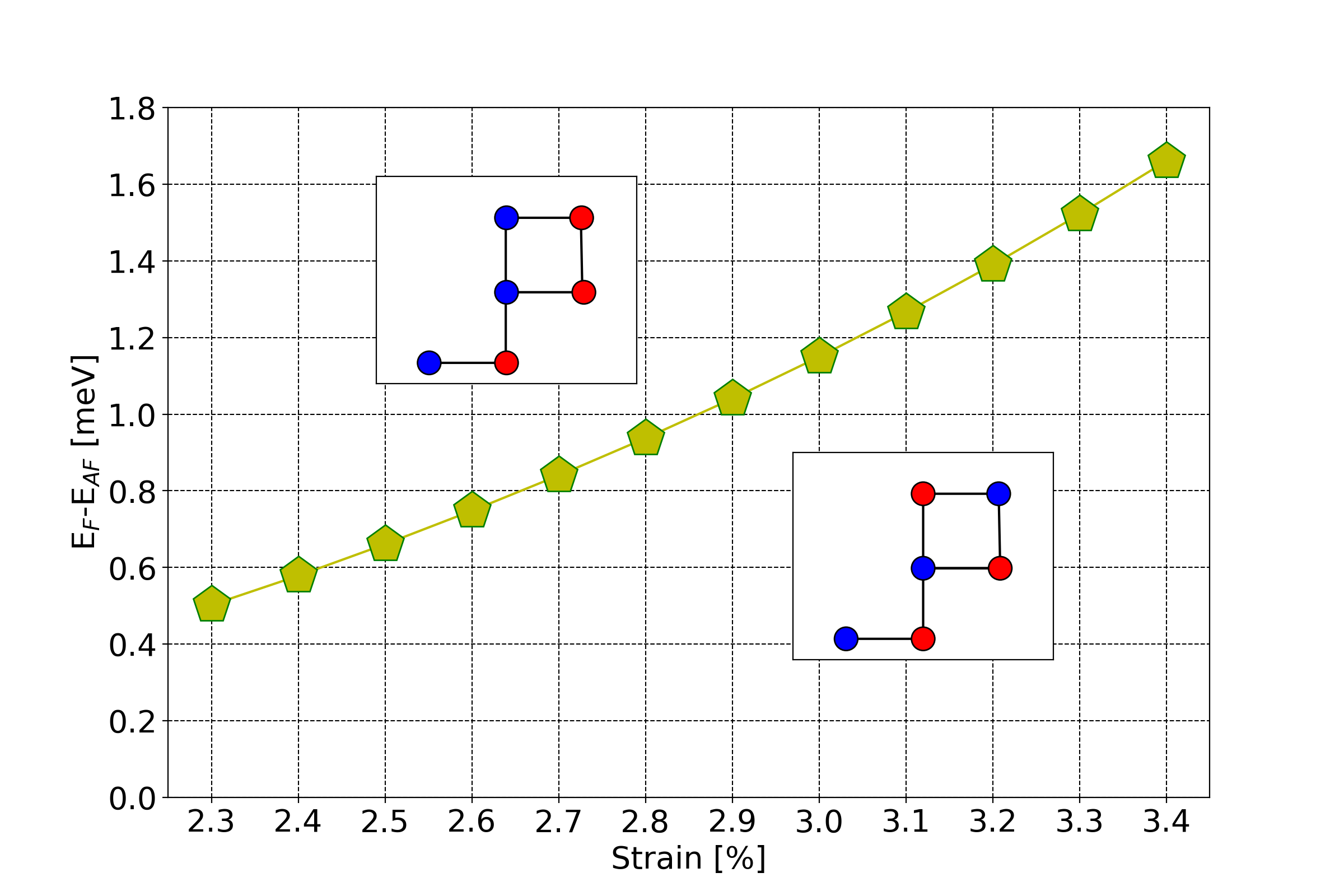}
    \caption{Energy difference per unit cell between the AFM and FM interlayer
      configurations of ABB trilayer graphene under uniaxial strain.}
    \label{fig:af_vs_f}
  \end{minipage}
\end{figure*}

\begin{table*}[t]
    \centering
    \caption{Strain and corrugation parameters for the different geometries. The table contains the average and maximum strain in all four types of soliton systems, for top (T), middle (M) and bottom (B) layers. The numbers 1 and 2 indicate the soliton on the left and right side respectively. The maximum and average strain values are in \% and the corrugation values are in \AA.}
    \label{tab:strain_corrugation}
    \scriptsize

\resizebox{1.0\textwidth}{!}{%
\begin{tabular}{@{}ll|*{6}{d{2}}|*{6}{d{2}}|*{6}{d{2}}|*{6}{d{2}}@{}}
    \hline\hline

    & & \multicolumn{6}{c|}{Type 1}
      & \multicolumn{6}{c|}{Type 2}
      & \multicolumn{6}{c|}{Type 3}
      & \multicolumn{6}{c}{Type 4} \\

    \cline{3-26}

    & & \multicolumn{2}{c}{T}
      & \multicolumn{2}{c}{M}
      & \multicolumn{2}{c|}{B}
      & \multicolumn{2}{c}{T}
      & \multicolumn{2}{c}{M}
      & \multicolumn{2}{c|}{B}
      & \multicolumn{2}{c}{T}
      & \multicolumn{2}{c}{M}
      & \multicolumn{2}{c|}{B}
      & \multicolumn{2}{c}{T}
      & \multicolumn{2}{c}{M}
      & \multicolumn{2}{c}{B} \\

    \cline{3-26}

    & & 1 & 2 & 1 & 2 & 1 & 2
      & 1 & 2 & 1 & 2 & 1 & 2
      & 1 & 2 & 1 & 2 & 1 & 2
      & 1 & 2 & 1 & 2 & 1 & 2 \\

    \hline

    \multirow{3}{*}{3 nm}
      & Max. strain 
      & -1.13 & 3.79 & 0.26 & 0.04 & 0.25 & 0.00
      & -0.82 & 3.80 & -1.14 & 3.80 & 0.70 & 0.04
      & 3.81 & -0.98 & -0.83 & 3.70 & -0.97 & 3.85
      & \multicolumn{6}{c}{\multirow{3}{*}{\Huge $\times$}} \\

      & Avg. strain 
      & -0.31 & 1.97 & 0.10 & 0.00 & 0.07 & 0.00
      & -0.18 & 1.97 & -0.16 & 1.97 & 0.26 & 0.00
      & 2.00 & -0.25 & -0.12 & 1.98 & -0.10 & 1.97 \\

      & Corrugation 
      & 2.87 & -0.04 & 1.07 & -0.07 & 0.97 & -0.07
      & 3.46 & -0.03 & 3.35 & -0.02 & 1.85 & -0.06
      & -0.48 & 2.65 & -3.02 & 0.21 & -3.15 & 0.16 \\

    \hline
    \multirow{3}{*}{4 nm}
      & Max. strain 
      & -1.03 & 2.84 & 0.27 & 0.05 & 0.25 & 0.00
      & -0.76 & 2.86 & -1.03 & 2.85 & 0.72 & 0.05
      & 2.84 & -0.80 & -0.71 & 2.73 & -0.85 & 2.91
      & \multicolumn{6}{c}{\multirow{3}{*}{\Huge $\times$}} \\

      & Avg. strain 
      & -0.36 & 1.50 & 0.12 & 0.00 & 0.09 & 0.00
      & -0.22 & 1.50 & -0.24 & 1.50 & 0.35 & 0.00
      & 1.54 & -0.26 & -0.17 & 1.51 & -0.15 & 1.50 \\

      & Corrugation 
      & 2.85 & -0.06 & 1.28 & -0.10 & 1.18 & -0.09
      & 3.63 & -0.04 & 3.51 & -0.04 & 2.35 & -0.07
      & -0.69 & 2.67 & -3.09 & 0.31 & -3.19 & 0.25 \\

    \hline
    \multirow{3}{*}{5 nm}
      & Max. strain 
      & -0.99 & 1.91 & 0.29 & -0.06 & 0.26 & 0.01
      & -0.74 & 1.89 & -0.98 & 1.91 & 0.75 & -0.05
      & 2.20 & -0.70 & -0.68 & 2.08 & -0.77 & 1.90
      & 4.29 & -0.80 & 0.17 & 0.17 & 0.02 & 0.13 \\

      & Avg. strain 
      & -0.43 & 1.22 & 0.16 & 0.00 & 0.13 & 0.00
      & -0.28 & 1.22 & -0.35 & 1.22 & 0.48 & 0.00
      & 1.28 & -0.27 & -0.22 & 1.24 & -0.21 & 1.23
      & 2.49 & -0.18 & 0.00 & 0.09 & 0.01 & 0.07 \\

      & Corrugation 
      & 2.87 & -0.09 & 1.58 & -0.13 & 1.46 & -0.13
      & 3.86 & -0.06 & 3.74 & -0.06 & 2.99 & -0.09
      & -0.97 & 2.67 & -3.19 & 0.44 & -3.28 & 0.38
      & -0.17 & 4.66 & -0.36 & 1.16 & -0.37 & 1.12 \\

      \hline
    \multirow{3}{*}{6 nm}
    & Max. strain
    & \multicolumn{6}{c|}{\multirow{3}{*}{\Huge$\times$}}
    & \multicolumn{6}{c|}{\multirow{3}{*}{\Huge$\times$}}
    & \multicolumn{6}{c|}{\multirow{3}{*}{\Huge$\times$}}
    & 3.58 & -0.75 & 0.16 & 0.17 & 0.02 & 0.13 \\
    
    & Avg. strain
    & \multicolumn{6}{c|}{}
    & \multicolumn{6}{c|}{}
    & \multicolumn{6}{c|}{}
    & 2.09 & -0.2 & -0.01 & 0.08 & 0.01 & 0.07 \\
    
    & Corrugation
    & \multicolumn{6}{c|}{}
    & \multicolumn{6}{c|}{}
    & \multicolumn{6}{c|}{}
    & -0.23 & 4.71 & -0.43 & 1.31 & -0.43 & 1.17 \\
    
    \hline\hline
\end{tabular}}
\end{table*}

\begin{table*}[t]
\centering
\caption{Magnetic parameters for the different geometries. The notation of the systems and the solitons is the same as in Table~\ref{tab:strain_corrugation}. The following quantities are shown: The average of the absolute value of the magnetic moments ($\langle |m| \rangle$), the standard deviation of the magnetic moments ($\sigma$), the value of the magnetic moment with the largest absolute value, and the median of the absolute value of the magnetic moments. All values are in the units of $10^{-3}\ \mu_B$.}
\label{tab:magnetic_moments}
\scriptsize
\resizebox{1.0\textwidth}{!}{%
\begin{tabular}{@{}ll|*{6}{d{2}}|*{6}{d{2}}|*{6}{d{2}}|*{6}{d{2}}@{}}

\hline\hline & &

\multicolumn{6}{c|}{Type 1} &
\multicolumn{6}{c|}{Type 2} &
\multicolumn{6}{c|}{Type 3} &
\multicolumn{6}{c}{Type 4} \\

\cline{3-26} & &

\multicolumn{2}{c}{T} &
\multicolumn{2}{c}{M} &
\multicolumn{2}{c|}{B} &
\multicolumn{2}{c}{T} &
\multicolumn{2}{c}{M} &
\multicolumn{2}{c|}{B} &
\multicolumn{2}{c}{T} &
\multicolumn{2}{c}{M} &
\multicolumn{2}{c|}{B} &
\multicolumn{2}{c}{T} &
\multicolumn{2}{c}{M} &
\multicolumn{2}{c}{B} \\

\cline{3-26} & &
1 & 2 & 1 & 2 & 1 & 2 &
1 & 2 & 1 & 2 & 1 & 2 &
1 & 2 & 1 & 2 & 1 & 2 &
1 & 2 & 1 & 2 & 1 & 2 \\
\hline

\multirow{4}{*}{3 nm}

& $\langle |m| \rangle$
& 1.04 & 2.77 & 1.66 & 1.57 & 2.16 & 2.14
& 3.08 & 9.60 & 1.81 & 6.20 & 1.56 & 2.05
& 6.03 & 2.31 & 2.99 & 8.77 & 2.41 & 9.87
& \multicolumn{6}{c}{\multirow{4}{*}{\Huge $\times$}} \\

& $\sigma$
& 1.04 & 2.78 & 1.67 & 1.57 & 2.16 & 2.14
& 3.19 & 9.81 & 1.83 & 6.25 & 1.57 & 2.05
& 6.08 & 2.33 & 3.14 & 8.89 & 2.43 & 9.96 \\

& $m_{\mathrm{max}}$
& 1.23 & 3.08 & 1.92 & 1.82 & 2.34 & 2.31
& 5.27 & 12.43 & 2.71 & 7.10 & 1.75 & 2.61
& 6.94 & 3.10 & 5.25 & 10.77 & 3.27 & 11.76 \\

& $\mathrm{median}(|m|)$
& 1.04 & 2.86 & 1.62 & 1.54 & 2.16 & 2.14
& 2.89 & 10.22 & 1.68 & 6.40 & 1.55 & 1.98
& 6.24 & 2.21 & 2.78 & 9.12 & 2.32 & 10.16 \\

\hline

\multirow{4}{*}{4 nm}

& $\langle |m| \rangle$
& 0.89 & 1.81 & 1.42 & 1.30 & 1.96 & 1.91
& 2.50 & 5.94 & 1.38 & 3.66 & 1.31 & 1.56
& 3.01 & 1.36 & 1.49 & 4.06 & 1.42 & 4.83
& \multicolumn{6}{c}{\multirow{4}{*}{\Huge $\times$}} \\

& $\sigma$
& 0.89 & 1.81 & 1.43 & 1.30 & 1.96 & 1.91
& 2.58 & 6.09 & 1.39 & 3.68 & 1.31 & 1.57
& 3.04 & 1.38 & 1.53 & 4.12 & 1.43 & 4.89 \\

& $m_{\mathrm{max}}$
& 1.04 & 1.94 & 1.69 & 1.55 & 2.13 & 2.07
& 4.30 & 8.08 & 1.80 & 4.11 & 1.72 & 2.21
& 3.75 & 2.08 & 2.42 & 5.05 & 2.28 & 6.07 \\

& $\mathrm{median}(|m|)$
& 0.89 & 1.84 & 1.41 & 1.28 & 1.95 & 1.91
& 2.32 & 6.15 & 1.35 & 3.76 & 1.27 & 1.46
& 3.06 & 1.25 & 1.31 & 4.20 & 1.34 & 5.01 \\

\hline

\multirow{4}{*}{5 nm}

& $\langle |m| \rangle$
& 0.77 & 1.32 & 1.20 & 1.10 & 1.77 & 1.67
& 2.03 & 4.30 & 1.14 & 2.59 & 1.22 & 1.28
& 1.64 & 0.72 & 0.72 & 2.01 & 0.75 & 2.32
& 27.74 & 1.68 & 1.54 & 1.40 & 0.98 & 1.64 \\

& $\sigma$
& 0.77 & 1.32 & 1.20 & 1.10 & 1.77 & 1.67
& 2.08 & 4.39 & 1.14 & 2.59 & 1.24 & 1.29
& 1.68 & 0.75 & 0.72 & 2.02 & 0.79 & 2.38
& 28.25 & 1.72 & 1.84 & 1.40 & 1.04 & 1.65 \\

& $m_{\mathrm{max}}$
& 1.03 & 1.44 & 1.45 & 1.35 & 1.97 & 1.85
& 3.40 & 5.90 & 1.31 & 2.83 & 1.81 & 1.96
& 2.29 & 1.27 & 1.02 & 2.43 & 1.55 & 3.35
& 33.98 & 2.71 & 3.16 & 1.63 & 2.00 & 2.14 \\

& $\mathrm{median}(|m|)$
& 0.74 & 1.32 & 1.18 & 1.08 & 1.77 & 1.68
& 1.88 & 4.38 & 1.13 & 2.62 & 1.13 & 1.17
& 1.60 & 0.62 & 0.71 & 2.04 & 0.62 & 2.32
& 28.89 & 1.58 & 1.37 & 1.37 & 0.82 & 1.62 \\

\hline

\multirow{4}{*}{6 nm}

& $\langle |m| \rangle$
& \multicolumn{6}{c|}{\multirow{4}{*}{\Huge $\times$}}
& \multicolumn{6}{c|}{\multirow{4}{*}{\Huge $\times$}}
& \multicolumn{6}{c|}{\multirow{4}{*}{\Huge $\times$}}
& 6.51 & 0.74 & 0.52 & 0.73 & 0.81 & 0.97 \\

& $\sigma$
& \multicolumn{6}{c|}{}
& \multicolumn{6}{c|}{}
& \multicolumn{6}{c|}{}
& 6.65 & 0.79 & 0.58 & 0.73 & 0.88 & 0.99 \\

& $m_{\mathrm{max}}$
& \multicolumn{6}{c|}{}
& \multicolumn{6}{c|}{}
& \multicolumn{6}{c|}{}
& 8.13 & 1.61 & 0.88 & 0.81 & 1.66 & 1.35 \\

& $\mathrm{median}(|m|)$
& \multicolumn{6}{c|}{}
& \multicolumn{6}{c|}{}
& \multicolumn{6}{c|}{}
& 6.78 & 0.62 & 0.56 & 0.75 & 0.71 & 0.96 \\

\hline\hline
\end{tabular}}
\end{table*}

\clearpage
\bibliography{apssamp}

\end{document}